\documentclass{cernyrep}
\usepackage[T1]{fontenc}
\usepackage[bookmarks, colorlinks=true, linktoc=page, pdftex, linkcolor=black, citecolor=black, urlcolor=blue]{hyperref}

\usepackage{fancyhdr}
\fancyhfoffset{4 mm}
\fancypagestyle{ARTTITLE}{%
\fancyhf{} 
\lhead{\hspace*{0cm} CERN Accelerator School Proceedings ---
{\it Beam Instrumentation} ---  Split,  Croatia, 2025\hfill}
\lfoot{\hspace{3mm} Available online at \url{https://cas.web.cern.ch/previous-schools}}
\rfoot{\thepage\hspace*{3mm}}
 
}

\usepackage{varwidth}
\usepackage{xcolor}
\usepackage{hepnames}
\usepackage{esint}
\usepackage{physics}
\begin{document}

\title{Measurement Principles}
\author{Gero Kube}
\institute{Deutsches Elektronen Synchrotron (DESY), Hamburg, Germany}

\begin{abstract}
	Beam diagnostics and instrumentation are essential components of all types of accelerators. A wide range of beam parameters must be measured to observe particle beams with the precision required for tuning, operating, and improving the machine. The fundamental mechanisms by which information is transferred from beam particles to the detector are described in order to derive suitable performance characteristics for the relevant beam properties.
\end{abstract}
\keywords{particle field; beam signal; beam instrumentation.}
\maketitle
\thispagestyle{ARTTITLE}

\section{Introduction}

Nowadays, particle accelerators play an important role in a wide range of fields. The number of accelerators worldwide is on the order of 30,000 and continues to grow steadily. While most of these devices are used for industrial and medical applications, such as ion implantation, electron-beam material processing and irradiation, non-destructive inspection, radiotherapy, and medical isotope production, the fraction of accelerators dedicated to basic scientific research is less than 1\% \cite{Hamm12}.

To support such a broad spectrum of applications, many different types of accelerators are required. For example, the Louvre Museum employs a 2 MV tandem Pelletron accelerator for ion-beam analysis studies \cite{AGLAE}. Cyclotrons are widely used for the production of medical isotopes for positron emission tomography (PET) and single-photon emission computed tomography (SPECT). Electron radiotherapy primarily relies on linear accelerators (linacs), whereas cyclotrons and synchrotrons are additionally used in proton therapy. Third-generation synchrotron light sources and diffraction-limited storage rings are based on electron synchrotrons, while short-wavelength free-electron lasers are driven by electron linacs. Neutrino beams for elementary particle physics are generated using large proton synchrotrons, and linear or circular colliders bring different species of particles, hadrons and/or leptons, into collision. In recent years, advanced accelerator concepts based on electron and proton beams have attracted increasing attention. These approaches aim to increase accelerating gradients by orders of magnitude through the use of novel power sources, such as lasers and relativistic particle beams, as well as new materials including dielectrics, metamaterials, and plasmas.

What all these machines have in common is the need to be commissioned and operated, which requires information about the beam to be transferred from the particles to the measurement device (beam monitor). This lecture is devoted to the fundamental mechanisms of information transfer from beam particles to diagnostic instruments. It further describes how this information can be used to derive suitable performance characteristics for the relevant beam properties.

\section{Electromagnetism and relativity}

\begin{figure}[!h]
	\begin{center}
		\includegraphics[width=7cm]{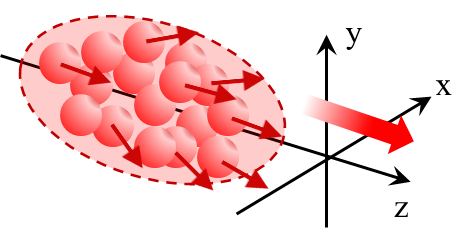}
		\caption{A particle bunch consisting of $N$ identical particles travels along the $z$--axis.}
		\label{fig:S2intro}
	\end{center}
\end{figure}

A typical particle bunch, schematically depicted in \Fref{fig:S2intro}, consists of a large number $N$ of identical particles, such as \Pp, \APproton, \Pepm, \Pn, \Pgamma, \Pmupm, or heavy ions. The motion of the individual particles is described in a six-dimensional phase space defined by the canonical coordinates ($x, y, z; p_x, p_y, p_z$). Assuming that the motion in the three spatial directions is decoupled, the projections onto the three orthogonal planes are commonly considered instead of the full six--imensional phase space. If the reference momentum $p_0$ is conserved, it is customary in accelerator physics to describe the particle motion in trace space rather than canonical phase space. In this representation, the momentum coordinates are replaced by the~corresponding divergences, e.g. $p_x \rightarrow x' = p_x/p_0$.

The particle beam can be described as a statistical ensemble characterized by the moments of its underlying distribution function. In particular, the first and second statistical moments are of special interest, as they define the mean and variance of the distribution. In the case of a particle beam, these moments can be directly related to beam parameters \cite{Streun17}:
\newline

\begin{tabular}{ll}
	\textbf{1$^{st}$ order:  beam centroid} \hspace*{1.5cm} & \textbf{2$^{nd}$ order:  beam distribution}\\
	mean values $<r_i>$  & rms values $<r_i^2>$ and correlations $<r_i r_j>$	\\
	- beam momenta $p_x, p_y, p_z$ & - momentum spread $\sigma_{\Delta p/p}$\\
	\hspace*{0.2cm} movement along $z$--axis: & \\
	\hspace*{0.4cm} $\Rightarrow~~p_z \approx p_0 \gg p_x, p_y$ & \\
	- beam location $z(t)$ & - bunch length $\sigma_{\Delta z}$\\
	- beam positions $x, y$ & - beam sizes $\sigma_{x, y}$\\
	- beam angles $x' = p_x/p_0$, $y'$ & - beam divergences $\sigma_{x', y'}$\\
	& \hspace*{0.2cm} correlations$\ldots$
\end{tabular}

The task of beam instrumentation is to extract information from the beam in order to determine its statistical moments. To achieve this, a connection between the measurement device (monitor) and the~beam must be established, allowing information to be transferred from the beam particles to the~monitor. This information transfer is typically based on a physical interaction, which should preferably:
\begin{itemize}
	\item[(a)] be non-disturbing for the beam,
	\item[(b)] be strong in order to provide good signal quality,
	\item[(c)] act over a long range such that measuring devices are placed in larger distances from the beam.	
\end{itemize}
\Tref{tab:Interaction} presents a compilation of the four fundamental interactions. A comparison of their relative strengths and interaction ranges shows that the electromagnetic interaction is particularly well suited for beam instrumentation. Consequently, almost all monitors used in accelerator beam diagnostics rely on the exploitation of the electromagnetic fields of the beam particles.

Since the electromagnetic force acts only on electric charge, the discussion in this report will be restricted to charged particle beams. Instrumentation for neutral particle beams, such as neutron (\Pn) and photon (\Pgamma) beams, will not be covered.
\begin{table}[!t]
	\begin{center}
		\caption{Comparison of fundamental interactions.}
		\label{tab:Interaction}
		\begin{tabular}{lllll}
			\hline\hline
			& \textbf{gravitational}  & \textbf{weak} & \textbf{electromagnetic} & \textbf{strong}\\
			\hline
			acting on: & mass-energy & flavor & electric charge & colour charge\\
			particles experiencing: & all particles  & quarks, leptons & electrically charged & quarks, gluons\\
			& with mass & & particles & \\
			exchange particle: & Graviton & \PWpm, \PZzero & \Pgamma & \Pg\\
			relative strength: & 6 $\times$ 10$^{-39}$ & 10$^{-5}$ & 1/137 & 1\\
			range / m: & $\infty$ & 10$^{-18}$ & $\infty$ & 10$^{-15}$\\
			\hline\hline
		\end{tabular}
	\end{center}
\end{table}

\subsection{Maxwell's equations and Lorentz transformation}

This section briefly summarizes the main aspects of electromagnetism and relativity to support the understanding of the following discussion. For a more detailed treatment, the reader is referred to specialized textbooks.

Maxwell’s equations constitute a set of four fundamental relations that form the theoretical foundation of classical electromagnetism. In SI units, they are commonly expressed in both differential and integral form as follows:
\begin{align}	 
	\vec{\nabla} \cdot \vec{E}(\vec{r}, t) & = \frac{\rho(\vec{r}, t)}{\varepsilon_0} & 
	\oiint_{\partial\Omega} \vec{E} \cdot \mathrm{d}\vec{S} & = \frac{1}{\varepsilon_0} \iiint_{\Omega} \rho\,\mathrm{d}V 
	\label{eq:S2gauss1}\\
	\vec{\nabla} \cdot \vec{B}(\vec{r}, t) & = 0 & 
	\oiint_{\partial\Omega} \vec{B} \cdot \mathrm{d}\vec{S} & = 0
	\label{eq:S2gauss2}\\
	\vec{\nabla} \times \vec{E}(\vec{r}, t) & = -\frac{\partial\vec{B}}{\partial t} (\vec{r}, t) & 
	\oint_{\partial\Sigma} \vec{E} \cdot {\rm d}\vec{l} & = - \frac{\mathrm{d}} {\mathrm{d}t} \iint_{\Sigma} \vec{B} \cdot {\rm d}\vec{S}
	\label{eq:S2faraday}\\
	\vec{\nabla} \times \vec{B}(\vec{r}, t) & = \mu_0 \vec{J}(\vec{r}, t) + \frac{1}{c^2} \frac{\partial\vec{E}}{\partial t}  & 
	\oint_{\partial\Sigma} \vec{B} \cdot \mathrm{d}\vec{l} & = \mu_0 \iint_{\Sigma} \vec{J} \cdot {\rm d}\vec{S} + \frac{1}{c^2} \frac{\mathrm{d}} {\mathrm{d}t} \iint_{\Sigma} \vec{E} \cdot \mathrm{d}\vec{S}.
	\label{eq:S2ampere}
\end{align}
Equations~(\ref{eq:S2gauss1}) and (\ref{eq:S2gauss2}) describe Gauss’s law for electrostatics and magnetism, respectively. Equation~(\ref{eq:S2faraday}) represents Faraday’s law of induction, while Eq.~(\ref{eq:S2ampere}) corresponds to Amp\`ere's law with Maxwell’s correction in the~form of the displacement current.

In order to apply this set of equations in the context of beam instrumentation, we consider a~point-like particle in the accelerator carrying charge $Q$ and moving with constant velocity $\vec{v}$. As input to Maxwell’s equations, the particle properties are expressed in terms of charge and current densities, which take the following form:
\[
\rho(\vec{r}, t) = Q \, \delta[\vec{r}(t)] \qquad \qquad
\vec{J}(\vec{r}, t) = Q \, \vec{v} \, \delta[\vec{r}(t)] \; .
\]
The solution of Maxwell’s equations yields the electromagnetic field of the particle, which acts as an~information carrier linking the beam particles to the measurement device and thereby providing information about the beam properties. In modern accelerators, however, particles typically travel at velocities $|\vec{v}| \approx c$, i.e. close to the speed of light, so that relativistic effects must be taken into account. Since the~current density depends on the particle velocity, relativistic effects also influence the resulting electromagnetic field. This dependence is widely exploited in beam instrumentation, particularly in high-energy electron accelerators.

The following paragraph briefly summarizes the basic concepts of special relativity and provides a foundation for understanding the electromagnetic field properties of relativistic particles, which will be derived subsequently.

\subsubsection{Special relativity at a glimpse}

\begin{figure}[!h]
	\begin{center}
		\includegraphics[width=8cm]{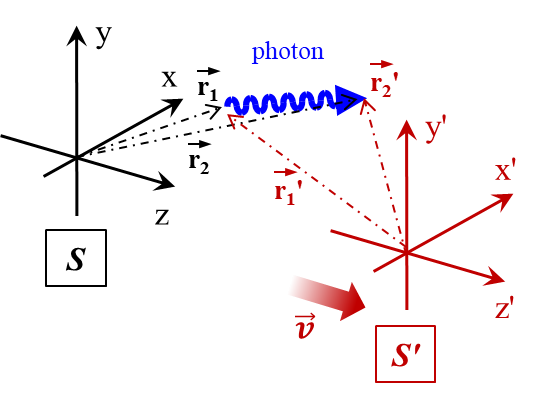}
		\caption{Observation of photon emission in two reference frames. The primed frame $S'$ moves with constant velocity $\vec{v}$ in the $z$-direction relative to the fixed reference frame $S$.}
		\label{fig:S2relativity}
	\end{center}
\end{figure}

The theory of special relativity can be derived formally from a small number of postulates. Einstein formulated his theory on the basis of the following two principles:
\begin{description}
	\item[Principle of relativity:] The laws of physics are invariant under transformations between two coordinate systems moving at constant velocity relative to each other (Lorentz invariance).
	\item[Invariance of the speed of light:] The speed of light \(c\) is the same for all observers, independent of the~relative motion of the source or the observer.
\end{description}
By way of illustration, two reference frames are considered as shown in \Fref{fig:S2relativity}. The primed frame $S'$ moves with constant velocity $\vec{v}$ in the $z$-direction relative to the fixed reference frame $S$. Two observers located at the origins of the respective frames follow the emission of a photon from a source point.
Due to the invariance of the speed of light $c$, the photon propagation velocity is the same in both frames and can be expressed as
\[
c = \frac{|\vec{r}_2 - \vec{r}_1|}{t_2 - t_1} = \frac{|\vec{r}^{~\prime}_2 - \vec{r}^{~\prime}_1|}{t^{~\prime}_2 - t^{~\prime}_1} = \left|\frac{\mathrm{d}\vec{r}}{\mathrm{d}t}\right| = \left|\frac{\mathrm{d}\vec{r}^{~\prime}}{\mathrm{d}t^{\prime}}\right| \stackrel{!}{=} \text{const.}
\]
From this expression, the following invariant is obtained:
\[
\mathrm{d}(ct)^2 - \mathrm{d}x^2 - \mathrm{d}y^2 - \mathrm{d}z^2 = 0,
\]
which has the same value (zero) in all inertial reference frames. Based on this invariant, the \emph{Lorentz transformation} of four-vectors can be derived, leading to the following set of transformation equations for the space-time coordinates:
\begin{align}
	x^{\prime} & = x, & z^{\prime} & = \gamma (z - \beta\;ct), \label{eq:S2LorentzTrafo}\\
	y^{\prime} & = y, & (ct)^{\prime} & = \gamma (ct - \beta\;z) \nonumber
\end{align}
with 
\begin{align}
	\beta & = \frac{|\vec{v}|}{c} & \qquad\text{the reduced velocity} \label{eq:S2beta}\\
	\intertext{and}
	\gamma & =  \frac{1}{\sqrt{1-\beta^2}}  & \qquad\text{the Lorentz factor.} \label{eq:S2gamma}
\end{align}
For the derivation of the Lorentz transformation equations, it is assumed that (1) the primed frame $S'$ moves with constant velocity $\vec{v}$ in the $z$-direction relative to the fixed reference frame $S$, as before; (2)~both reference frames coincide at time $t = t' = 0$; and (3) any point with coordinate $z'$ is at rest in the primed frame and thus moves together with it.

The inverse transformation from the moving frame $S'$ to the fixed reference frame $S$ can then be obtained simply by replacing $\beta \rightarrow -\beta$.

In accelerator physics, the Lorentz factor and the reduced velocity are widely used quantities that must be computed frequently. Below, a short list of kinematical relations is provided that is useful for determining $\beta$ and $\gamma$:
\begin{align}
	&\text{particle momentum:} & \vec{p} & = m \vec{v} = \gamma m_0 \vec{v} =  \gamma m_0 \vec{\beta} c & & \\
	&\text{total energy:} & E & = m c^2 = \gamma m_0 c^2 & \Rightarrow\hspace*{0.5cm}	& E^2  = (pc)^2 + (m_0c^2)^2
	\label{eq:S2MassShell}\\
	&\text{kinetic energy:} & E & = T_{kin} + m_0c^2  & \Rightarrow\hspace*{0.5cm} & T_{kin}  = m_0c^2 (\gamma - 1).
\end{align}
Here, $m_0$ denotes the particle rest mass and $m_0c^2$ the corresponding rest energy. From this compilation, it follows that the Lorentz factor and the reduced velocity can be readily derived from
\begin{equation}
	\beta = \frac{pc}{E} \, , \qquad\mathrm{and}\qquad \gamma = \frac{E}{m_0c^2} = 1 + \frac{T_{kin}}{m_0c^2}. \label{eq:S2bg}
\end{equation}
As an example, $\beta$ is calculated for a proton with a total energy of $E$ = 1\UTeV{}. The proton rest-mass energy is $m_0c^2 =$ 938\UMeV{}, and according to Eq.~(\ref{eq:S2bg}) the Lorentz factor is given by $\gamma = \frac{E}{m_0c^2} = 1066.1$. Using Eq.~(\ref{eq:S2gamma}), $\beta$ can be expressed as $\beta = \sqrt{1-\gamma^{-2}} = 0.99999956 \approx 1$, i.e. the proton is fully relativistic.

So far, the particle dynamics can be described, i.e. it is possible to transform the particle trajectory from the rest frame $S(x, y, z, ct)$ into a moving frame $S'(x', y', z', ct')$, and vice versa, using the~Lorentz transformation and the corresponding values of $\beta$ and $\gamma$. However, of particular interest is the~transformation of the \emph{information carrier}, namely the electromagnetic field, which will be discussed in the~following paragraph.

\subsubsection{Transformation of the electromagnetic field}

As before, the primed frame $S'$  moves with constant velocity $\vec{v}$ in the $z$-direction relative to the fixed reference frame $S$. For the electromagnetic field, the vector potential $\vec{A}(\vec{r}, t)$ and the scalar potential $\phi(\vec{r}, t)$ are considered. Analogous to the space–time coordinates $(ct, \vec{r})$, both potentials can be combined into a four-vector, which transforms in analogy to Eq.~(\ref{eq:S2LorentzTrafo}). Exploiting the relation
\begin{equation}
	\vec{B} (\vec{r}, t) = \vec{\nabla} \times \vec{A}(\vec{r}, t)\, , \qquad\qquad \vec{E} (\vec{r}, t) = -\vec{\nabla} \phi(\vec{r}, t) - \frac{\partial}{\partial t} \vec{A}(\vec{r}, t)
	\label{eq:S2potential}
\end{equation}
between the potentials and the electromagnetic field, the transformation of the latter can be expressed as follows:
\begin{align}
	E^{\prime}_x & = \gamma \left[ E_x - v B_y \right] \, , & B^{\prime}_x & = \gamma \left[ B_x + \frac{v}{c^2} E_y \right] \, , \nonumber \\
	E^{\prime}_y & = \gamma \left[ E_y + v B_x \right] \, , & B^{\prime}_y & = \gamma \left[ B_y - \frac{v}{c^2} E_x \right] \, , \label{eq:S2trafoEB}\\
	E^{\prime}_z & = E_z\, , & B^{\prime}_z & = B_z \, . \nonumber
\end{align}
The comparison of Eqs.~(\ref{eq:S2LorentzTrafo})~and~(\ref{eq:S2trafoEB}) reveals a fundamental difference in the structure of the transformation equations. This difference arises from the fact that the electromagnetic field vector cannot be represented as a four-vector, unlike the space–time coordinates: the $\vec{E}$-field is a polar vector, whereas the~$\vec{B}$-field is an axial (pseudo)vector.

Furthermore, it is interesting to note that the Lorentz transformation in Eq.~(\ref{eq:S2trafoEB}) mixes the electric and magnetic fields. As a result, a field component may appear in one reference frame even if it is absent in another. This aspect will be illustrated in the example discussed in the next section.

\begin{figure}[!h]
	\begin{center}
		\includegraphics[width=12.cm]{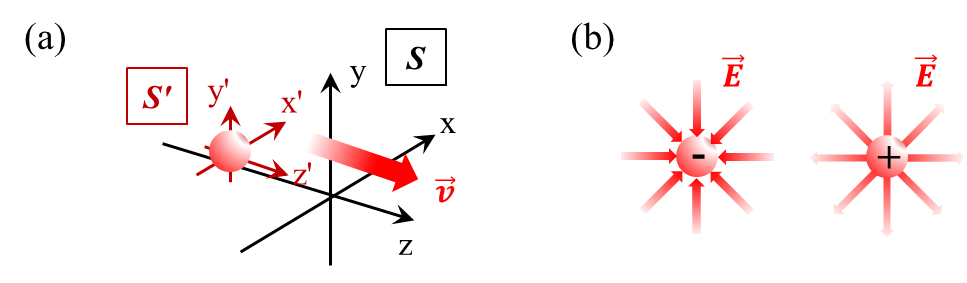}
		\caption{(a) Sketch of the geometry: the moving frame $S'$ is the rest frame of the point charge, while the fixed frame $S$ corresponds to the laboratory frame. (b) In its rest frame $S'$, the point charge exhibits a radially symmetric field distribution.}
		\label{fig:S2pcharge}
	\end{center}
\end{figure}

\subsection{Electromagnetic field of a moving charge}

n the following, a point charge is considered moving with constant velocity 
$\vec{v}$ in the $z$-direction in the~laboratory frame (fixed reference frame $S$), see \Fref{fig:S2pcharge}(a). The moving frame $S'$ is the rest frame of the point charge. In this frame, the field is purely Coulombic, i.e. it consists only of an electric field, while the~magnetic field vanishes.
The field of the moving charge in the laboratory frame is obtained by transforming the Coulomb field from the moving frame $S'$ to the fixed frame $S$. This requires applying the transformation equations in Eqs.~(\ref{eq:S2LorentzTrafo})~and~(\ref{eq:S2trafoEB}), using the substitution $\vec{v} \rightarrow -\vec{v}$.

The Coulomb field of the particle, expressed in its primed rest frame $S'$, is given by
\begin{equation}
	\vec{E}^{~\prime}(\vec{r}^{~\prime}) = \frac{Q}{4\,\pi\,\varepsilon_0} \frac{\vec{r}^{~\prime}}{r^{\prime~3}}
	= \frac{Q}{4\,\pi\,\varepsilon_0} \frac{1}{[x'^{~2} + y'^{~2} + z'^{~2}]^{3/2}}
	\begin{pmatrix}
		x' \\ y' \\ z'
	\end{pmatrix}
	\label{eq:S2Coulomb}
\end{equation}
and exhibits radial symmetry, as schematically shown in \Fref{fig:S2pcharge}(b). To determine the field in the laboratory frame, two successive Lorentz transformations must be performed. In the first step, the field is transformed according to Eq.~(\ref{eq:S2trafoEB}), while still expressed in the primed coordinates, i.e. $\vec{E}'(\vec{r}^{~\prime}) \rightarrow \vec{E}(\vec{r}^{~\prime})$. In the second step, a transformation of the spatial coordinates is carried out, $\vec{E}(\vec{r}^{~\prime}) \rightarrow \vec{E}(\vec{r})$, which yields
\begin{equation}
	\vec{E}(\vec{r}, t) = \frac{Q}{4\,\pi\,\varepsilon_0} \frac{\gamma}{[x^2 + y^2 + \gamma^2 (z - vt)^2]^{3/2}}
	\begin{pmatrix}
		x \\ y \\ z - vt
	\end{pmatrix}
	~ .
	\label{eq:S2Coulomb2}
\end{equation}
For the subsequent discussion, the spatial field distribution is of greater interest than the full spatio-temporal dependence. Therefore, the static case $t = 0$ is considered. Furthermore, the angle $\vartheta$, defined as the angle between the direction of motion $\hat{z}$ and the observation point $\vec{r}$, is introduced via $\cos\vartheta = \frac{z}{r}$. With this substitution, the field in the laboratory frame can be rewritten in the form
\begin{eqnarray}
	\vec{E}(\vec{r}, t) & = & A_{rel} \cdot  \frac{Q}{4\,\pi\,\varepsilon_0} \frac{\vec{r}}{r^3} \label{eq:S2Coul}\\
	\text{with} && A_{rel} = \frac{1 - \beta^2}{(1 - \beta^2 \sin^2\vartheta)^{3/2}} \; .\nonumber
\end{eqnarray}

\begin{figure}[!t]
	\begin{center}
		\includegraphics[width=13.cm]{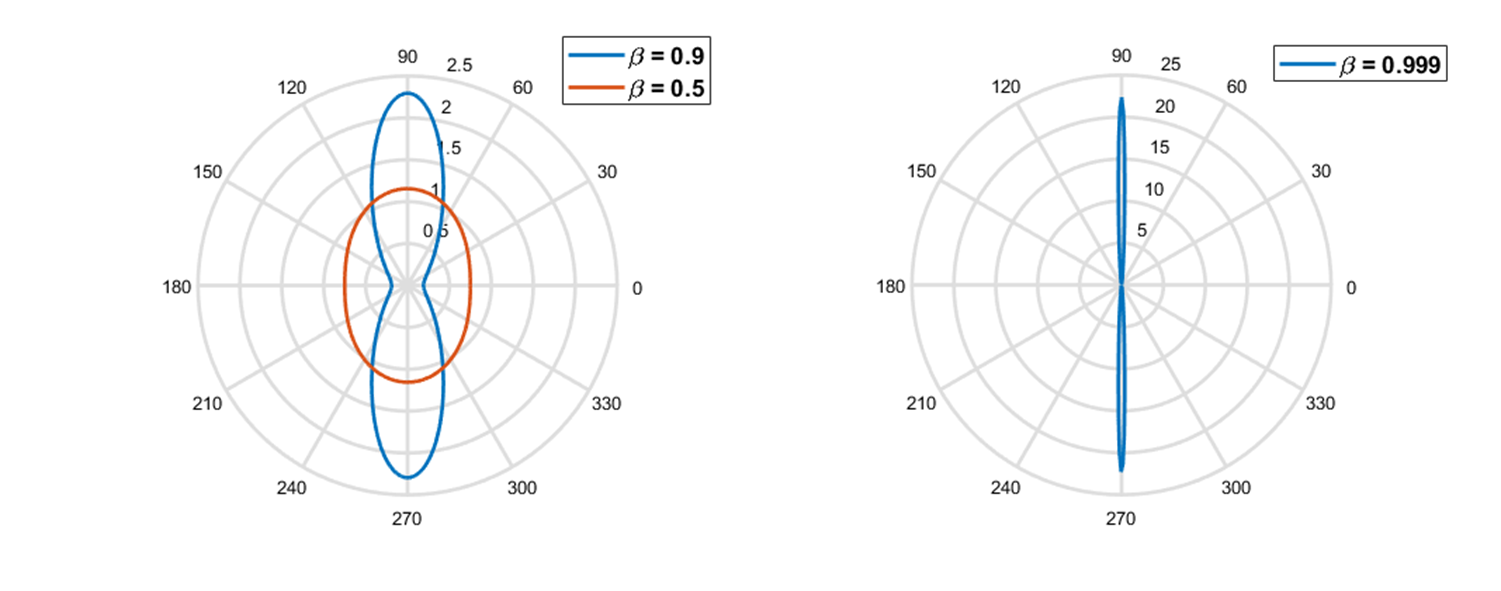}
		\caption{Relativistic modification factor according to Eq.~(\ref{eq:S2Coul}), shown in polar coordinates for different particle velocities $\beta$. For small velocities, the field exhibits nearly spherical symmetry. With increasing $\beta$, it becomes increasingly compressed in the transverse direction.}
		\label{fig:S2Rmodify}
	\end{center}
\end{figure}

Equation~(\ref{eq:S2Coul}) represents the Coulomb field of a point charge modified by a relativistic factor $A_{rel}$, which depends on the beam energy, or equivalently on the reduced velocity $\beta$. In Figure~\ref{fig:S2Rmodify}, $A_{rel}$ is shown in polar coordinates with the particle velocity $\beta$ as a parameter. As can be seen, with increasing particle speed the longitudinal field component is strongly suppressed, while the amplitude of the transverse component steadily increases.
If the velocity $v$ approaches the speed of light $c$, the electromagnetic field becomes purely transverse. This can be shown directly from Eq.~(\ref{eq:S2Coul}) by evaluating the angular dependence: setting $\vartheta$ to 0$^{\circ}$ (or 180$^{\circ})$ for the longitudinal component, and $\vartheta$ to 90$^{\circ}$
(or 270$^{\circ}$) for the transverse component, yields:
\begin{equation}
	E_{\|}(r) = \frac{1}{\gamma^2} \cdot \frac{Q}{4\,\pi\,\varepsilon_0} \frac{1}{r^2} \; ,
	\qquad\qquad 
	E_{\bot}(r) = \gamma \cdot \frac{Q}{4\,\pi\,\varepsilon_0} \frac{1}{r^2} \; .
	\label{eq:S2CoulField}
\end{equation}

\begin{figure}[!b]
	\begin{center}
		\includegraphics[width=12.cm,clip]{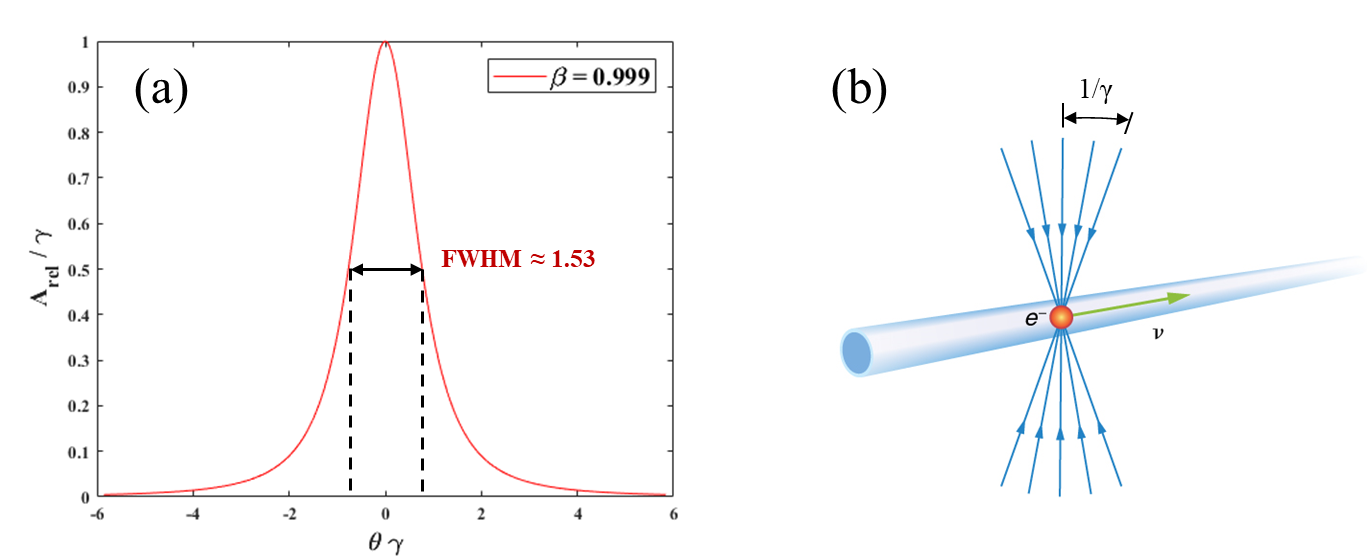}
		\caption{(a) Relativistic modification factor, normalized to its maximum value according to Eq.~(\ref{eq:S2Coul}). (b) Illustration of the Lorentz boost: the electric field of the particle is represented by a bundle of field lines with a half-opening angle of $1/\gamma$. Figure adapted from \cite{Relativity}.}
		\label{fig:S2Arel}
	\end{center}
\end{figure}
In order to characterize the Lorentz-induced squeezing of the electric field, the relativistic modification factor $A_{rel}$ is examined. Since the field becomes strongly concentrated perpendicular to the~direction of motion, it is more convenient to define the angle in Eq.~(\ref{eq:S2Coul}) with respect to this transverse direction rather than the longitudinal ($z$) axis. Therefore, the angle $\vartheta$ is replaced by $\theta = \frac{\pi}{2} - \vartheta$ in~Eq.~(\ref{eq:S2Coul}).
Plotting $A_{rel}$, normalized to its maximum value $\gamma$, as a function of $\theta$ yields a narrow angular distribution as shown in \Fref{fig:S2Arel}(a). A measure of the field squeezing is the full width at half maximum (FWHM) of this distribution, which can be approximated by
\begin{equation}
	\Delta\theta_{FWHM} = 1.53 \, \frac{1}{\gamma}. 
	\label{eq:S2width}
\end{equation}
In the limit $\gamma \gg 1$, i.e. with increasing particle energy, the electric field becomes increasingly “flattened” toward the plane perpendicular to the direction of motion.
This effect is often illustrated schematically, as shown in \Fref{fig:S2Arel}(b): the electric field of the particle is represented as a bundle of field lines with a~characteristic half-opening angle of $1/\gamma$.

Next, the magnetic field is considered. While no magnetic field exists in the particle rest frame $S'$, a non-zero $\vec{B}$-field arises in the laboratory frame due to the Lorentz transformation Eq.~(\ref{eq:S2trafoEB}). With the~electric field $\vec{E}^{~\prime}(\vec{r}^{~\prime})$ given by Eq.~(\ref{eq:S2Coulomb}) and the magnetic field $\vec{B}^{~\prime}(\vec{r}^{~\prime}) = 0$ in $S'$, the Lorentz transformation yields
\begin{equation}
	\vec{B}(\vec{r}, t) = \frac{\mu_0\,Q}{4\,\pi} \frac{v\,\gamma}{[x^2 + y^2 + \gamma^2 (z - vt)^2]^{3/2}}
	\begin{pmatrix}
		-y \\ x \\ 0
	\end{pmatrix}
	\label{eq:S2Bfield}
\end{equation}
for the field in the laboratory frame $S$. Analogously to the discussion of the electric field, only the spatial field distribution is considered for the magnetic field (static case $t = 0$). It is then instructive to examine the non-relativistic limit $\gamma \rightarrow 1$, which yields
\begin{equation}
	\vec{B}(\vec{r}) = \frac{\mu_0}{4\,\pi} Q \frac{1}{r^3}
	\begin{pmatrix}
		-v y \\ v x \\ 0
	\end{pmatrix}
	= \frac{\mu_0}{4\,\pi} Q \frac{\vec{v} \times \vec{r}}{r^3} \; .
	\label{eq:S2BioSavart}
\end{equation}
The latter equation is nothing else than the Biot-Savart law in magnetostatics.

Furthermore, the comparison of Eqs.~(\ref{eq:S2Coulomb2})~and~(\ref{eq:S2Bfield}) reveals the following important relation between the fields of a moving charged particle:
\begin{equation}
	\vec{B}(\vec{r}, t) = \frac{1}{c^2} \; \vec{v} \times \vec{E}(\vec{r}, t) \; ,
	\label{eq:S2EBfield}
\end{equation}
i.e. the two fields are mutually perpendicular. The same conclusion can also be reached by noting that the scalar product of the electric and magnetic fields is invariant under Lorentz transformations:
\[
\vec{E}(\vec{r}, t) \cdot \vec{B}(\vec{r}, t) = 
\vec{E}^{~\prime}(\vec{r}^{~\prime}, t^{\prime}) \cdot \vec{B}^{~\prime}(\vec{r}^{~\prime}, t^{\prime}) \; .
\]
According to this relation, if either $\vec{E}$ or $\vec{B}$ vanishes in one reference frame, as is the case for the magnetic field in $S'$, then in all other frames the electric and magnetic fields are necessarily orthogonal to each other.

\subsection{Conclusion}

In order to summarize this chapter, the following points are of particular importance for particle beam instrumentation and should be kept in mind:
\begin{itemize}
	\item The information transfer between beam particles and the measuring device (monitor) is governed by the electromagnetic interaction, which couples to the electric charge of the particles. Consequently, beam instrumentation for neutral particles (\Pn, \Pgamma, \ldots) is not covered in this context.
	\item The electromagnetic field of beam particles acts as an information carrier and is used to determine beam properties.
	\item A basic understanding of Maxwell’s equations and special relativity is required to describe the~electromagnetic field of the particles.
	\item The electromagnetic field of a point charge is strongly affected by relativistic effects. A characteristic parameter is therefore the Lorentz factor \(\gamma = E/(m_0 c^2)\). The value of \(\gamma\) increases either with rising beam energy or with decreasing rest mass. Consequently, relativistic effects are particularly pronounced for high-energy electron or positron beams.
	\item The electric field of an ultra-relativistic particle is almost purely transverse and scales with the~Lorentz factor according to
	\[
	\vec{E}_{\parallel} \propto \gamma^{-2}\;, \qquad\qquad \vec{E}_{\perp} \propto \gamma \; .
	\]
	The magnetic field observed in the laboratory frame is a direct consequence of the Lorentz transformation.
\end{itemize}

\section{Measurement principles}

In this chapter, the underlying measurement principles are introduced. A monitor used in charged-particle beam instrumentation must extract information from the beam particles via electromagnetic interactions and transmit it to the detector system. This interaction can be exploited in different ways:
\begin{enumerate}
	\item Coupling to the electromagnetic field of the particle, which is carried along with the moving charge.
	\item Coupling to the electromagnetic field of the particle once it is separated from the charge and propagates freely as radiation.
	\item Exploiting the energy deposition resulting from the interaction of the particle’s electromagnetic field with matter.
	\item Exploiting the interaction of an externally applied electromagnetic field with the charged particle.
\end{enumerate}
In the following, these different mechanisms will be discussed in more detail.

\subsection{Coupling to the electromagnetic field of the particle, carried along with the moving charge}

This type of interaction is widely used, for example, in beam charge and beam current measurements, in beam position monitoring, and also in bunch length measurements.

Following Refs.~\cite{Belohrad10,Belohrad11}, the concept of a wall image current is introduced to understand how the~beam signal is generated. It is assumed that the charged particles travel through metallic vacuum chambers of the accelerator. These chambers are evacuated beam pipes bounded by electrically conducting material, ideally with zero longitudinal resistance. Any moving charged particle generates an electromagnetic field. As discussed in the previous section, the electric field is associated with the charge, while the magnetic field arises from its motion. Due to the relativistic motion of the particles, the Lorentz boost compresses the electric field in the direction of propagation, which can be illustrated as a bundle of field lines with a characteristic half-opening angle $1/\gamma$.
\begin{figure}[ht]
	\begin{center}
		\includegraphics[width=5cm]{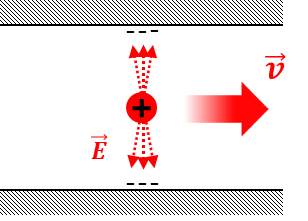}
		\caption{A moving charged particle induces image charges of opposite sign on the inner surface of the vacuum chamber.}
		\label{fig:S3WIC}
	\end{center}
\end{figure}
At the inner surface of the vacuum chamber, image charges of opposite sign are induced, see \Fref{fig:S3WIC}. As the beam particles propagate, they are continuously accompanied by these mirror charges. These mirror charges are referred to as the \emph{Wall Image Current} (WIC) and form an inseparable counterpart to the beam current.

According to Gauss’ flux theorem in Eq.~(\ref{eq:S2gauss1}):
\[
\oiint_{\partial\Omega} \vec{E}(\vec{r}, t) \cdot {\rm d}\vec{S} = \frac{1}{\varepsilon_0} \iiint_{\Omega} \rho(\vec{r}, t)\,\mathrm{d}V \; ,
\]
the beam charge and the induced image charges neutralize each other outside the vacuum chamber. In other words, $\rho = 0$ if the integration volume $\Omega$ encloses both charge contributions. As a consequence, there is no electric field outside the beam pipe, and direct coupling to the particle beam’s electric field is not possible.

An equivalent situation holds for the magnetic field of the particle beam, which is described by Amp\`ere's law in Eq.~(\ref{eq:S2ampere}):
\[
\oint_{\partial\Sigma} \vec{B}(\vec{r}, t) \cdot \mathrm{d}\vec{l} = \mu_0 \iint_{\Sigma} \vec{J}(\vec{r}, t) \cdot {\rm d}\vec{S} \; .
\]
Choosing an integration path $\partial\Sigma$ as a closed loop around the beam pipe outside the vacuum chamber, and taking into account that the wall image current (WIC) has equal magnitude but opposite sign to the~beam current (to first order), the sum of beam and image currents cancels, i.e. $\vec{J} = 0$. As a consequence, the~magnetic field outside the beam pipe is effectively neutralized. Therefore, it is also not possible to couple to the particle beam’s magnetic field from outside the vacuum chamber.

More precisely, the electromagnetic fields do not vanish immediately outside the vacuum chamber. Instead, they are strongly attenuated, with an attenuation governed by the frequency-dependent skin depth. However, for most practical beam instrumentation applications, particularly for high-resolution monitors installed in environments with non-magnetic vacuum chambers of high conductivity, the particle field outside the beam pipe can be assumed to vanish to a very good approximation.

In conclusion, there is no direct access to the electromagnetic field of beam particles outside a~conventional metallic accelerator vacuum chamber. However, to obtain useful beam signals, two main approaches for signal extraction exist:
\begin{itemize}
	\item coupling to the beam field inside the vacuum chamber;
	\item enabling the beam field to extend to the outside by using materials with very low conductivity.
\end{itemize}
Both methods are briefly described in the following.

\subsubsection{Beam field coupling inside the vacuum chamber}

To circumvent field cancellation outside the accelerator vacuum chamber, the signal-extraction antenna must be placed between the primary source (i.e. the particle beam) and the induced image charges and currents in the metallic chamber. In this way, the integration paths in Eqs.~(\ref{eq:S2gauss1}) and (\ref{eq:S2ampere}) do not enclose both contributions simultaneously. Consequently, the coupling structure has to be installed inside the vacuum chamber.

A moving charged particle carries both electric and magnetic fields, and coupling can be achieved through either component. Depending on the mechanism, this is referred to as

\begin{description}
	\item[capacitive] coupling, when the particle’s electric field is used as the signal source,
	\item[inductive] coupling, when the particle’s magnetic field is exploited.
\end{description}
\begin{figure}[!t]
	\begin{center}
		\includegraphics[width=15.5cm]{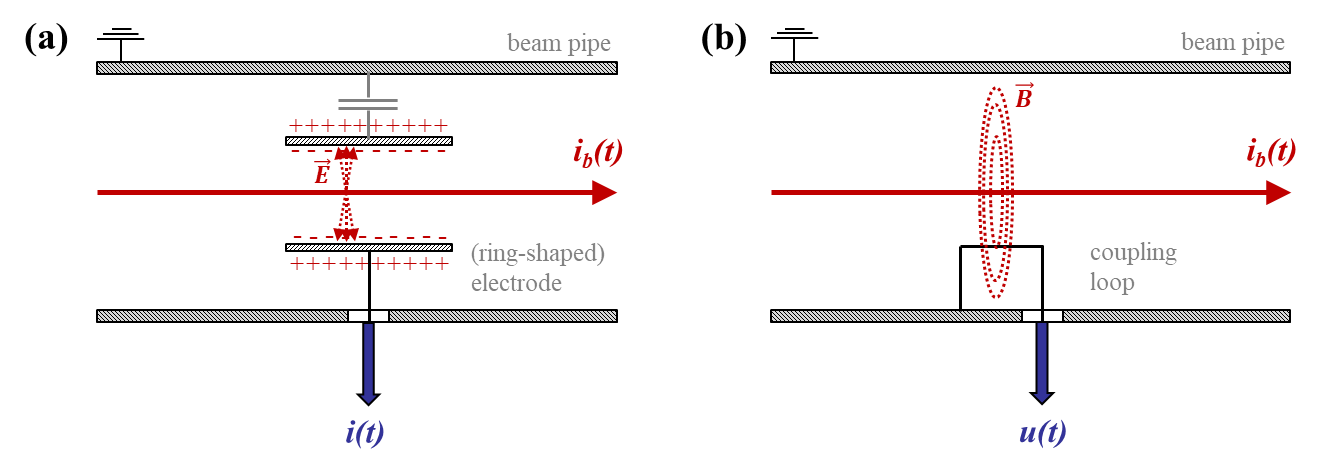}
		\caption{Operational principle of (a) capacitive and (b) inductive signal extraction. The left-hand picture shows a cross-section of a ring-shaped electrode.}
		\label{fig:S3coupling}
	\end{center}
\end{figure}
Figure~\ref{fig:S3coupling} shows a schematic view of both mechanisms. In the case of capacitive coupling, a moving charged particle passes an electrode and induces time-varying image charges on the electrode surface via its electric field, thereby generating a displacement current $i = \oint_{\partial\Sigma} \vec{H} \cdot \mathrm{d}\vec{l}$. This current is driven by the~potential difference between the electrode and the vacuum chamber and is given by
\begin{equation}
	i(t) = \varepsilon_0 \frac{\mathrm{d}} {\mathrm{d}t} \iint_{\Sigma_1} \vec{E} \cdot \mathrm{d}\vec{S} \; .
	\label{eq:S3ampere}
\end{equation}
according to Amp\`ere's law, Eq.~(\ref{eq:S2ampere}).

In the case of inductive coupling, the moving charged particle passes the coupling loop and induces an induction voltage $u = \oint_{\partial\Sigma} \vec{E} \cdot {\rm d}\vec{l}$ via its time-varying magnetic field, which is determined by
\begin{equation}
	u(t) = -\frac{\mathrm{d}} {\mathrm{d}t} \iint_{\Sigma_2} \vec{B} \cdot {\rm d}\vec{S}
	\label{eq:S3faraday}
\end{equation}
according to Faraday's law of induction Eq.~(\ref{eq:S2faraday}).

Both monitor types are similar and can be used to extract the same information. Following the~discussion in \cite{Strehl06}, the signal strengths of both extraction methods are compared. For this purpose, a~cylindrical coordinate system is assumed, with the particle velocity $\vec{v} = v\,\hat{e}_z$ directed along the $\hat{z}$-axis. Both fields exhibit rotational symmetry about the $z$-axis. Furthermore, in the ultra-relativistic limit, it is assumed that the electric field has only a radial component $E_r = |E\,\hat{e}_r|$. According to Eq.~(\ref{eq:S2EBfield}), the corresponding magnetic field has only an azimuthal component $B_{\vartheta} = |B\,\hat{e}_{\vartheta}|$, which can be expressed as
\[
B_{\vartheta} = \frac{1}{c^2}\, v \, E_r = \frac{\beta}{c} \, E_r \; .
\]
Inserting these expressions into Eqs.~(\ref{eq:S3ampere}) and (\ref{eq:S3faraday}), the signal ratio is obtained as
\[
\left|\frac{i(t)}{u(t)}\right| = \frac{c\,\varepsilon_0}{\beta}\,
\frac{\frac{\mathrm{d}}{\mathrm{d}t} \iint_{\Sigma_1} E_r \mathrm{d}S}
{\frac{\mathrm{d}}{\mathrm{d}t} \iint_{\Sigma_2} E_r \mathrm{d}S} \; .
\]
$\Sigma_1$ denotes the area of the pickup electrode, while $\Sigma_2$ represents the area of the coupling loop. In most practical designs, these areas are comparable, such that the ratio of the corresponding integral terms is of order unity. To compare the two induced voltages, broadband signal processing with a characteristic impedance of $R = 50~\Omega$ is assumed, which leads to
\begin{equation}
	\left|\frac{R\,i(t)}{u(t)}\right| = \left|\frac{u_{cap}}{u_{ind}}\right| \approx \frac{R\,c\,\varepsilon_0}{\beta} = \frac{0.133}{\beta} \;  .
	\label{eq:S3CapInd}
\end{equation}
From Equation~(\ref{eq:S3CapInd}), it follows that inductive coupling provides higher sensitivity than capacitive coupling. However, due to the high sensitivity of simple loop pickups to rapidly varying magnetic stray fields, which are always present in an RF accelerator environment, capacitive pickups are generally preferred as beam monitors.

\subsubsection{Beam field extension to the outside}

\begin{figure}[!t]
	\begin{center}
		\includegraphics[width=15.5cm]{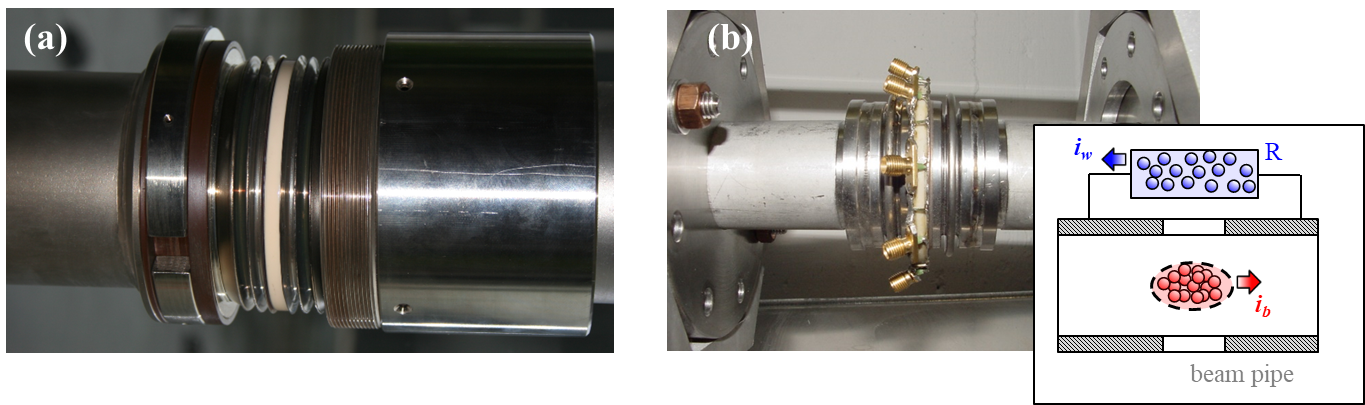}
		\caption{a) Ceramic insert in the metallic vacuum chamber for a beam current monitor at HERAp (DESY, Hamburg, Germany). (b) Principle and technical implementation of a wall current monitor from FLASH (DESY, Hamburg, Germany). Photos courtesy K. Knaack, R. Neumann, N. Wentowski (DESY).}
		\label{fig:S3outside}
	\end{center}
\end{figure}

Outside a metallic vacuum chamber, the electromagnetic field produced by a moving charged particle is too weak to be used for beam instrumentation. Nevertheless, it is possible to couple to the beam signal from the outside or to transmit it to a measurement device simply by interrupting the conducting path of the chamber. Technically, this is achieved by inserting a non-conductive material, usually ceramic, in series with the metallic beam pipe. As an example, \Fref{fig:S3outside}(a) shows a ceramic insert used for a beam current monitor at the HERAp accelerator at DESY (Hamburg, Germany).

The absence of a continuous metallic boundary allows the electromagnetic field to expand into the~space outside the vacuum chamber, enabling field coupling in air. In addition to the extended field reach, this approach simplifies the monitor design, as several constraints imposed by the vacuum environment (e.g. cleanliness requirements and in-vacuum cooling) can be eliminated. By installing a toroidal transformer around the gap, made of a material with high relative permeability, the AC component of the~beam current can be measured. A monitor based on this principle is referred to as an AC or \emph{Fast Beam Current Transformer} (FBCT).

In the case of conducting the beam signal to a measurement device, the non-metallic interruption forces the wall image current (WIC) to find an alternative path. A key advantage for beam instrumentation is that this alternative path can be defined and controlled by the instrument designer. As shown in the~example in \Fref{fig:S3outside}(b), the high-frequency component of the WIC can be guided through a load resistor connected in series with the vacuum chamber. This produces a voltage drop proportional to the~beam intensity, which can be measured across the gap. A photograph of the technical implementation of this monitor concept is also shown; this device is known as a \emph{Wall Current Monitor} (WCM).

\subsubsection{Remarks}
Besides the signal extraction schemes discussed above, alternative methods exist, which are only briefly addressed here. Further information can be found, e.g., in Ref.~\cite{Wendt18,Levefre25}.

Similar to the case of electromagnetic field expansion into the space outside the vacuum chamber using a non-metallic insert, field expansion can also be achieved inside the vacuum chamber by introducing an electromagnetic discontinuity in the metallic beam pipe. This principle is exploited in cavity monitors to extract information about beam position and intensity. The resulting field expansion leads to the excitation of resonant modes within the cavity, which are used in passive, beam-driven cavity monitors.

Another interesting application that exploits the electromagnetic field carried by a moving charge is its use for inducing local environmental modifications. This principle is utilized, for example, in bunch length measurements based on electro-optical techniques. In these methods, charged particles passing close to an electro-optical crystal (such as ZnTe or GaP) induce a change in the crystal’s refractive index via the interaction between the particle’s Coulomb field and the crystal medium, known as the~Pockels effect. The information about the longitudinal bunch profile is thereby encoded as a change in refractive index, which can be converted into an intensity variation using a combination of a laser beam and polarizers.

\subsection{Coupling to the electromagnetic field emitted as radiation by a moving charge}

This type of interaction is widely used, for example, in beam size and profile measurements in the longitudinal and both transverse planes.

Radiation generated by high-energy particle beams is widely used for beam instrumentation. Depending on the mechanism of radiation production, the emitted wavelength range extends from the THz to the X-ray regime, enabling beam profile measurements in both the longitudinal and transverse planes over a broad range. The information about beam properties is carried by electromagnetic fields that are separated from the charged particles themselves. These freely propagating fields can be measured as radiation at large distances from the beam, even outside the accelerator tunnel. Depending on the mechanism responsible for the separation of the electromagnetic field, the radiation process is referred to by different names. Examples include synchrotron radiation, transition radiation, diffraction radiation, parametric X-ray radiation, Cherenkov radiation, and Smith–Purcell radiation. A comprehensive overview of radiation emission from ultrarelativistic particles can be found, for example, in the textbooks \cite{TerMikaelian72}-\cite{Potylitsyn11}. The following discussion is mainly based on Refs.~\cite{Kube14,Kube07}; further details can be found there and in the~references therein.

\subsubsection{Radiation generation mechanism}

In the following, the process of radiation generation is briefly explained in terms of the separation of the~pseudo- or virtual-photon field associated with a charged particle (Weizsäcker–Williams approximation \cite{Weiz34,Will34}). In this picture, the various radiation processes can be interpreted as different mechanisms for separating virtual photons from the particle.

A key aspect of the discussion is again the Lorentz contraction of the particle’s electromagnetic field, characterized by the Lorentz factor $\gamma = E / m_0 c^2$, see Eq.~(\ref{eq:S2bg}). For ultrarelativistic particle energies, the electric field becomes almost entirely transverse. The degree of contraction is described by the~field opening angle $1/\gamma$, while the field extension range scales proportionally with $\gamma$; see \Fref{fig:S2Arel}(b) and Eq.~(\ref{eq:S2CoulField}).

In the limiting case $\gamma \rightarrow \infty$, the electromagnetic field becomes completely transverse and corresponds to a plane wave, which is the classical description of a photon. This situation occurs either for particles with zero rest mass (e.g. real photons) or, approximately, when the beam energy approaches the~ultrarelativistic regime. Due to the similarity between a real photon and the electromagnetic field of an ultrarelativistic charged particle, the action of the particle can be described in terms of so-called virtual or pseudo photons. However, in order to observe radiation in the far field, the virtual-photon field bound to the beam particle must be separated from the particle itself.

In circular accelerators, this separation is achieved by forces acting on the charged particle due to the magnetic fields of the bending magnets. The resulting radiation is referred to as {\it synchrotron radiation}. In linear accelerators, by definition, no beam bending occurs. Instead, the separation can be achieved by acting on the virtual photons themselves through structures that diffract the particle’s electromagnetic field away from the beam. The analogy between real and virtual photons provides an intuitive interpretation of these processes. Real photons can be refracted or reflected at a surface, and the same applies to virtual photons. In this case, the emitted radiation is called {\it Forward/Backward Transition Radiation}. Likewise, edge diffraction is well known in classical optics; the corresponding effect for virtual photons is referred to as {\it Diffraction Radiation}. Real photons can also be diffracted by a grating, and the analogous process for virtual photons gives rise to {\it Smith-Purcell Radiation}. Finally, high-energy real photons (X-rays) can be diffracted by the three-dimensional lattice structure of a crystal. Similarly, when a charged particle beam traverses a crystal, {\it Parametric-X Radiation} is emitted.

At this point, it should be emphasized that hadrons possess a comparatively large rest mass. As a~consequence, the Lorentz factor $\gamma$ is significantly smaller than for electrons at comparable beam energies. Therefore, radiation-based signal extraction is the exception rather than the rule in hadron accelerators.

The mechanism of radiation generation can be illustrated particularly well using the concept of the mass shell, which follows directly from the famous Einstein relation $E = mc^2$. This term refers to the mass hyperboloid in energy–momentum space that describes the solutions of Eq.~(\ref{eq:S2MassShell}),\\
\begin{equation}
	E^2  = (pc)^2 + (m_0c^2)^2 \; .
	\label{eq:S3MassShell}
\end{equation}
\begin{figure}[!t]
	\begin{center}
		\includegraphics[width=10.cm]{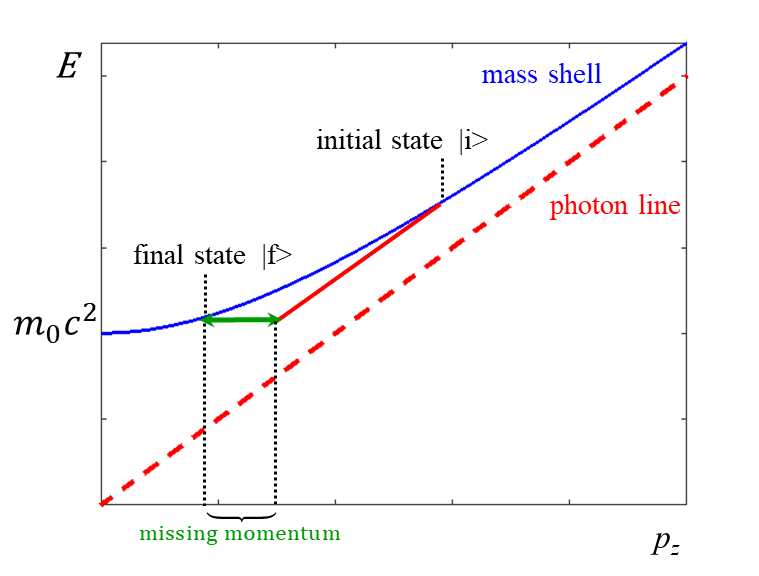}
		\caption{Energy–momentum conservation and the concept of the mass shell. The behavior of every real particle with nonzero mass is governed by Eq.~(\ref{eq:S2MassShell}), represented by the solid mass-shell curve. Photons, being massless particles, follow the dashed photon line. A particle cannot undergo a direct transition from the initial state $\ket{i}$ to the final state $\ket{f}$ through radiation emission alone, because energy and momentum conservation cannot be simultaneously fulfilled. An additional momentum transfer must therefore be provided externally.}
		\label{fig:S3MassShell}
	\end{center}
\end{figure}
For simplicity, the subsequent discussion considers only the one-dimensional projection along the direction of particle motion ($\hat{z}$), see \Fref{fig:S3MassShell}. Each real particle satisfies this relation and is said \emph{to be on the mass shell}. If a particle loses energy, it undergoes a transition from the initial state $\ket{i}$ to the final state $\ket{f}$. Photons, being massless particles, are also described by an energy-momentum relation. However, due to the absence of a mass term, the expression can be written in the simplified form
\[
E  = pc = \hbar\omega
\]
which corresponds to the dashed line in \Fref{fig:S3MassShell}. If the particle’s energy loss is caused by radiation emission, energy and momentum conservation must be satisfied for the combined system of particle and photon. As can be seen from \Fref{fig:S3MassShell}, a direct transition from $\ket{i}$ to $\ket{f}$ is not possible under pure photon emission alone, as a momentum mismatch remains. This missing momentum must be supplied externally, either through a transverse force (as in synchrotron radiation in circular accelerators) or via diffractive material structures that enable field separation (as in radiation generation in linear accelerators).

A unique case is that of Cherenkov radiation. This type of radiation is emitted in a medium where the speed of light is reduced to $c/n$, with $n(\omega)$ denoting the (frequency-dependent) refractive index of the material. If $n(\omega) > 1$, the slope of the photon line in \Fref{fig:S3MassShell} is reduced such that it can intersect the~mass shell at two points. In other words, in the case of Cherenkov radiation, a direct transition from $\ket{i}$ to $\ket{f}$ is possible without requiring an external momentum transfer.

The mass-shell concept provides valuable insight into fundamental radiation properties. Assuming that the energy transfer of the charged particle from the initial to the final state is small and fully converted into the radiated photon energy, i.e. $\hbar\omega = E_i - E_f$, it is straightforward to derive an expression for the~photon energy from Eq.~(\ref{eq:S3MassShell}):
\begin{equation}
	\hbar\omega  = \delta\vec{p} \cdot \vec{v} \; .
	\label{eq:S3MassShell2}
\end{equation}
Here, $\delta\vec{p}$ denotes the particle momentum difference between the states $\ket{i}$ and $\ket{f}$, and $\vec{v}$ is the particle velocity vector, see Ref.~\cite{TerMikaelian72}. Considering momentum conservation and assuming that an additional momentum $\vec{q}$ is supplied to compensate for the missing momentum, the momentum difference can be written as
\[
\delta\vec{p} = \vec{p}_i - \vec{p}_f = \frac{\hbar\omega}{c}\hat{k}\sqrt{\varepsilon} + \vec{q}.
\]
In the derivation of this expression, it is assumed that the photon is emitted with momentum $\hbar\vec{k} = \hbar k \hat{k}$ in a medium characterized by dielectric constant $\varepsilon$. Inserting this expression into Eq.~(\ref{eq:S3MassShell2}) and introducing the angle $\theta$ between the photon wave vector and the direction of motion of the charged particle yields a~general expression for the emitted photon energy:
\begin{equation}
	\hbar\omega  = \frac{\vec{q}\cdot\vec{v}}{1 - \beta\sqrt{\varepsilon}\cos\theta} \; .
	\label{eq:S3MassShell3}
\end{equation}
The factor $[1 - \beta\sqrt{\varepsilon}\cos\theta]$ in Eq.~(\ref{eq:S3MassShell3}) represents the relativistic Doppler effect \cite{TerMikaelian72}, resulting in a frequency shift toward higher photon energies that is characteristic of all radiation phenomena involving ultrarelativistic charged particles.

In the following sections, several radiation mechanisms that are frequently used for beam diagnostic applications in circular and linear accelerators are briefly described.

\subsubsection{Circular motion: synchrotron radiation}

Synchrotron radiation (SR) is a versatile tool for beam profile measurements due to its non-invasive nature. While, in principle, SR from insertion devices or bending magnets can be used for monitoring beam parameters, in practice most accelerators employ bending-magnet radiation-based profile monitors, primarily due to space constraints. Owing to the relativistic energies of the particles, the emitted radiation exhibits advantageous properties \cite{Hofmann04}. The radiation process is non-invasive, and the spectrum is continuous from the infrared to the X-ray regime. As a consequence, the photon energy can be selected according to the requirements of the specific diagnostic application. Typically, the spectrum is characterized by the critical energy
\begin{equation}
	\hbar\omega_c = \frac{3}{2}\hbar c \frac{\gamma^3}{\rho}
	\label{eq:S3critEnergy}
\end{equation}
with $\gamma$ the Lorentz factor and $\rho$ the dipole bending radius. The natural divergence of the radiation, which depends on the polarization state, is very small; in the case of horizontal polarization, the vertical opening angle is approximately $1/\gamma$.

\begin{figure}[!t]
	\begin{center}
		\includegraphics[width=9cm]{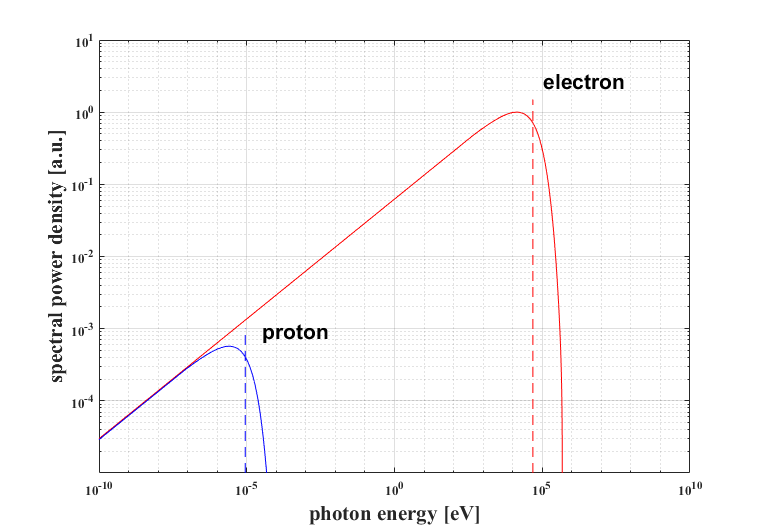}
		\caption{SR spectral power density for an electron and a proton with the same kinetic energy $T$ = 20\UGeV{}. The~bending magnet radius is $\rho$ = \Unit{370}{m}. The dashed lines indicate the critical energy according to Eq.~(\ref{eq:S3critEnergy}).}
		\label{fig:S3SRspec}
	\end{center}
\end{figure}

Figure~\ref{fig:S3SRspec} shows the calculated spectral power density for an electron and a proton with the same total energy. As can be seen from this comparison, radiation emission from the proton is strongly suppressed due to its larger rest mass and the correspondingly smaller Lorentz factor, according to Eq.~(\ref{eq:S2bg}).
\begin{figure}[!b]
	\begin{center}
		\includegraphics[width=12cm]{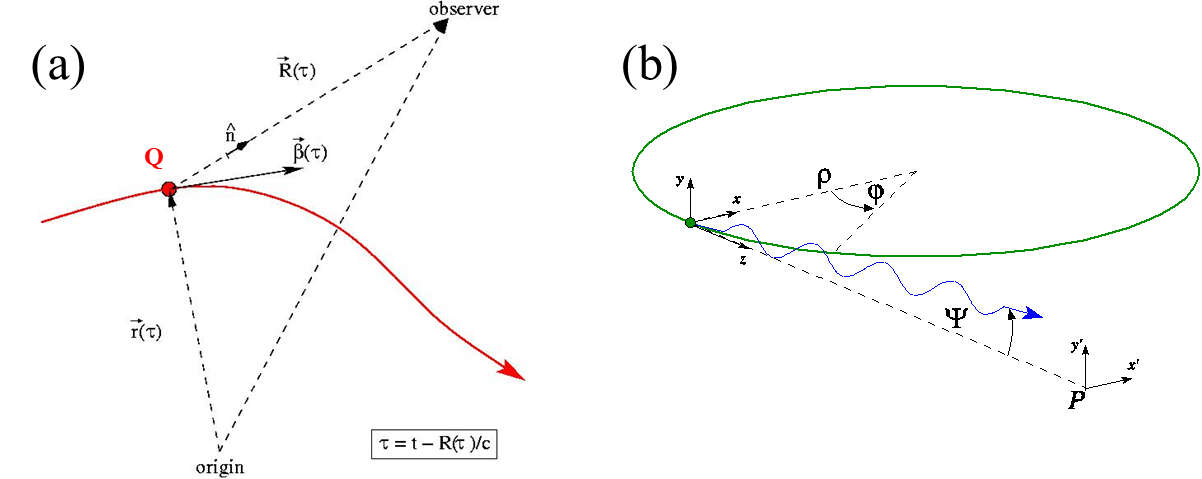}
		\caption{Geometry for the description of the Li\'{e}nard--Wiechert fields for a particle in arbitrary (left) and linear (right) motion.}
		\label{fig:S3SyncGeo}
	\end{center}
\end{figure}

SR is typically used to image the beam and to measure the transverse beam size for beam emittance determination. In this context, the monitor resolution is of particular interest, which requires knowledge of the electromagnetic field of the source. In the following, the field derivation is briefly outlined, starting from the Li\'{e}nard-Wiechert potentials. These describe the classical electromagnetic field of a point charge $Q$ in arbitrary motion in terms of a scalar and a vector potential in Lorentz gauge and form the basis of a~fully relativistically consistent description of time-dependent electromagnetic fields. With the geometry depicted in \Fref{fig:S3SyncGeo}(a), the Li\'{e}nard-Wiechert potentials can be expressed as
\begin{equation}\label{eq:S3LenWpot}
	\phi(\vec{R}, t) = \frac{Q}{4\pi\,\varepsilon_0}\,\left(\frac{1}{R (1 - \hat{n}\cdot \vec{\beta})}\right)_{\tau}, \qquad \vec{A}(\vec{R}, t) = \frac{\mu_0\,Q}{4\pi}\, \left(\frac{\vec{\beta}c}{R (1 - \hat{n}\cdot \vec{\beta})}\right)_{\tau} \; .
\end{equation}
The index $\tau$ indicates that the potentials must be evaluated at the retarded time $\tau = t - R(\tau)/c$. With knowledge of these potentials, the fields are derived according to Eq.~(\ref{eq:S2potential}). The standard approach found in most electrodynamics textbooks is to derive the fields in the time domain
\begin{eqnarray}\label{eq:S3LenWf}
	&& \hspace*{-1.cm} \vec{E}(\vec{R}, t) = \frac{Q}{4\pi\,\varepsilon_0}\,
	\left(\frac{(1 - \beta^2)(\hat{n}-\vec{\beta})}
	{R^2(1-\hat{n}\cdot\vec{\beta})^3} +
	\frac{\hat{n}\times[(\hat{n}-\vec{\beta}) \times \dot{\vec{\beta}}]}
	{cR(1-\hat{n}\cdot\vec{\beta})^3}\right)_{\tau}\\
	&& \hspace*{2cm} \vec{B}(\vec{R}, t) = \frac{1}{c}\,(\hat{n}\times\vec{E})_{\tau} \nonumber 
	\; .
\end{eqnarray}
The first term in Eq.~(\ref{eq:S3LenWf}), which does not depend on the acceleration (the so-called velocity term), describes uniform particle motion. It can be shown that this term and Eqs.~(\ref{eq:S2Coulomb2})~and~(\ref{eq:S2Bfield}) derived on the~basis of Lorentz transformed fields are equivalent. In the far-field approximation, the velocity term is usually neglected because it decreases quadratically with the distance to the observer. Furthermore, in order to eliminate the explicit dependence on the retarded time, the fields are transformed into the Fourier domain, resulting in
\begin{eqnarray*}
	\vec{E}_{\omega}(\omega) & \approx & \frac{i\, \omega Q}{4\pi\sqrt{2\pi}\varepsilon_0 c R} \int\limits_{-\infty}^{+\infty} {\mathrm{d}\tau} \; [\hat{n} \times [\hat{n} \times \vec{\beta}]] \; e^{-i\omega(\tau - R(\tau)/c)}\\
	\vec{B}_{\omega}(\omega) & = & \frac{1}{c} \; [\hat{n} \times \vec{E}_{\omega}(\omega)] \; .
\end{eqnarray*}

If the special case of particle motion along a circular orbit is considered, as depicted in \Fref{fig:S3SyncGeo}(b), the fields can be expressed as follows:
\begin{align}
	E_{\omega, x}(\omega) & = & E_{\sigma} & = & -\frac{\sqrt{3} Q \gamma}{(2\pi)^{3/2}\varepsilon_0 c R} \; \frac{\hbar\omega}{2\hbar\omega_c}\; (1 + \gamma^2\Psi^2) \;
	\mathrm{K_{2/3}}\left[\frac{\hbar\omega}{2\hbar\omega_c}\, (1 + \gamma^2\Psi^2)^{3/2}\right] \, , \label{eq:S3sync}\\
	E_{\omega, y}(\omega) & = & E_{\pi} & = & i\frac{\sqrt{3} Q \gamma}{(2\pi)^{3/2}\varepsilon_0 c R} \frac{\hbar\omega}{2\hbar\omega_c} \; \gamma\Psi \sqrt{1 + \gamma^2\Psi^2} \;
	\mathrm{K_{1/3}}\left[\frac{\hbar\omega}{2\hbar\omega_c}\, (1 + \gamma^2\Psi^2)^{3/2}\right] \, . \nonumber
\end{align}
$K_{1/3}$ and $K_{2/3}$ are modified Bessel functions of the second kind, $\hbar\omega$ is the photon energy, and $\Psi$ denotes the photon emission angle in the vertical plane, as indicated in \Fref{fig:S3SyncGeo}(b). Equation~(\ref{eq:S3sync}) is the~standard representation of the fields and is commonly used in textbooks on synchrotron radiation, see e.g. \cite{Hofmann04}. The~horizontal field component is referred to as $\sigma$-polarization, and the vertical component as $\pi$-polarization. A key advantage of this derivation is that it yields an analytical expression for the~synchrotron radiation fields. However, the resulting radiation fields are only approximate, since the far-field approximation is used in the derivation. Furthermore, this approach assumes emission from a~single point; additional resolution-broadening effects, such as depth-of-field and orbit curvature, must therefore be introduced separately, see e.g. Refs.~\cite{Andersson95,Kube04}.

Based on the work described in Ref.~\cite{Chubar95}, an alternative approach for synchrotron radiation field calculations has become increasingly widespread in beam diagnostics. A key advantage is that this method is exact in the sense that it does not rely on the far-field approximation, and effects such as depth-of-field and orbit curvature are included directly. The starting point is again the Li\'{e}nard–Wiechert potentials, but in this case they are Fourier transformed directly, and the fields are derived in the frequency domain, resulting in an integral equation.
\begin{equation}
	\vec{E}_{\omega}(\omega) = \frac{i \omega Q}{4\pi \varepsilon_0 c} \int\limits_{-\infty}^{+\infty} \mathrm{d}z \; \frac{1}{R(z)} \left[\vec{\beta}(z) - \left(1 + \frac{i c}{\omega R(z)} \right) \hat{n}(z) \right] e^{i \omega \tau(z)}
	\label{eq:S3nearfield1}
\end{equation}
with the retarded time expressed in terms of the electron longitudinal position $z$ as
\begin{equation}
	\tau = \int_0^z \frac{\mathrm{d}z}{c \beta_z} = \frac{1}{c} \int_0^z \mathrm{d}z \; \left[1 + \frac{1 + (\gamma \beta_{\bot})^2}{2 \gamma^2}\right] \; .
	\label{eq:S3nearfield2}
\end{equation}
With knowledge of the particle orbit, the fields are directly accessible according to Eqs.~(\ref{eq:S3nearfield1}) and (\ref{eq:S3nearfield2}). The resulting integrals must be evaluated numerically, which can be done with high accuracy using, for example, numerical near-field calculation methods \cite{Chubar95}, in order to study resolution-broadening effects. Codes such as SRW \cite{Chubar98} or SPECTRA \cite{Tanaka01} are freely available and enable computations that preserve all phase information required for subsequent propagation of the radiation through optical components. In SRW, even the propagation is implemented within the framework of scalar diffraction theory, using methods from Fourier optics.

Besides numerical near-field calculations, analytical approaches also exist in which the disturbed wavefront is described by an additional phase factor, allowing effects such as orbit curvature and depth-of-field to be included directly in the radiation field description \cite{Bosch99,Chubar99,Geloni05}.

\subsubsection{Constant linear motion}

\begin{figure}[!h]
	\begin{center}
		\includegraphics[width=13cm]{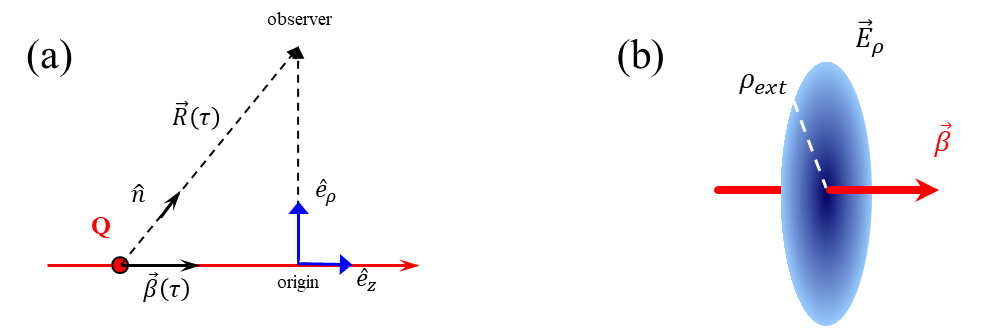}
		\caption{(a) Geometry for the description of the Li\'{e}nard–Wiechert fields for a particle in uniform linear motion. (b) The field of the moving particle is represented as a virtual-photon field disk with radius $\rho_{ext} \approx \gamma\lambda$.}
		\label{fig:S3LinGeo}
	\end{center}
\end{figure}

For the discussion of radiation generation in linear accelerators, the electromagnetic field of a point charge $Q$ in uniform linear motion is considered. The particle field is again described by the Li\'{e}nard–Wiechert fields in Eq.~(\ref{eq:S3LenWf}). However, in this case the second term in the expression (the acceleration term) vanishes, since no acceleration is present by definition. Due to the rotational symmetry of the problem, it is convenient to use a cylindrical coordinate system, as shown in \Fref{fig:S3LinGeo}(a). In this system, the electric field can be expressed as \cite{TerMikaelian72}
\begin{eqnarray}
	\vec{E}_{\omega}(\rho, z, \omega) & = & \frac{1}{4\pi \varepsilon_0} \frac{Q \kappa}{\pi v} \; e^{i\frac{\omega}{v}z} \left( \mathrm{K_1} (\kappa\rho) \; \hat{e}_{\rho} - \frac{i}{\gamma} \; \mathrm{K_0}  (\kappa\rho) \; \hat{e}_z \right) \nonumber \\
	&& \mathrm{with} \qquad \kappa = \frac{2 \pi}{\lambda \beta \gamma}
	\label{eq:S3PseudoPhot}
\end{eqnarray}
and $K_0$ and $K_1$ are modified Bessel functions of the second kind. The field representation is essentially the Fourier transform of the field of a moving point charge given in Eq.~(\ref{eq:S2Coulomb2}). While $K_0$ is already smaller than $K_1$, it follows from Eq.~(\ref{eq:S3PseudoPhot}) that in the ultrarelativistic limit $\gamma \rightarrow \infty$, the contribution from the longitudinal component can be neglected entirely. In this limit, the particle field exhibits a pancake-like structure. It is this field configuration that is associated with the concept of pseudo photons, which provides a useful framework for describing different radiation generation mechanisms.

With increasing distance $\rho$ from the beam orbit, the field decreases according to the $K_1$ dependence. It is convenient to define an effective radial field extension $\rho_{ext}$ by setting the argument of the~Bessel function equal to one, i.e.
\begin{equation}\label{eq:S3FieldExt}
	\rho_{ext} = \frac{\lambda \beta \gamma}{2 \pi} \approx \gamma \lambda \; .
\end{equation}
In a descriptive picture, the virtual-photon field can be interpreted as a radial field disk with radius $\rho_{ext}$, see \Fref{fig:S3LinGeo}(b). The angular distribution of the virtual-photon field is given by
\begin{equation}\label{eq:S3WVang}
	\frac{\mathrm{d}^2 W}{\mathrm{d}(\hbar\omega) \mathrm{d}\Omega} = \frac{\alpha}{\pi^2} \frac{\theta^2}{(\gamma^{-2} + \theta^2)^2} \;,
\end{equation}
with $\alpha$ the fine-structure constant and $\theta$ the angle between the virtual-photon wave vector and the direction of motion of the charged particle.
\begin{figure}[!t]
	\begin{center}
		\includegraphics[width=8cm]{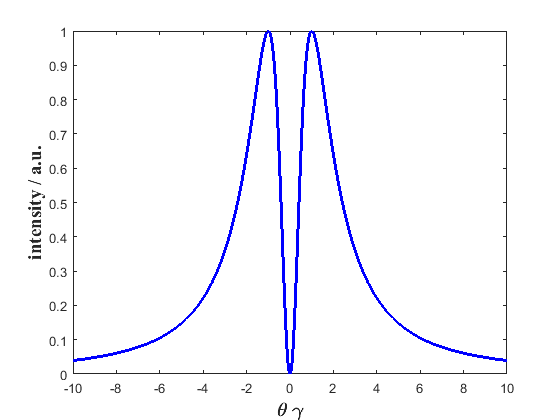}
		\caption{Calculated angular distribution of the virtual-photon field according to Eq.~(\ref{eq:S3WVang}).}
		\label{fig:S3virtPhot}
	\end{center}
\end{figure}
Figure~\ref{fig:S3virtPhot} shows the calculated angular distribution of the~virtual-photon field associated with the charged particle, according to Eq.~(\ref{eq:S3WVang}). As can be seen, it exhibits a~characteristic double-lobe structure with a central minimum. The intensity maxima occur at angles close to $\pm 1/\gamma$. It is interesting to note that this structure is transferred to the real photons (radiation) when the field is separated from the beam. In other words, all radiation phenomena originating from the~virtual-photon field exhibit an intensity minimum in the direction of motion of the charged particle beam.

In the following, some radiation phenomena are briefly described in terms of their field-separation mechanisms and their applications in particle beam diagnostics.

\subsubsubsection{Transition radiation}

When a charged particle passes the boundary between two media with different dielectric constants, broadband electromagnetic radiation is emitted, known as transition radiation. For beam diagnostic purposes, the visible part of this radiation (optical transition radiation, OTR) is predominantly used. A~backward-viewing geometry is typically chosen, in which the screen is inclined at 45$^{\circ}$ with respect to the beam axis and the observation is made at 90$^{\circ}$. In a typical monitor setup, the beam is imaged via OTR using standard lens optics, and the recorded intensity distribution provides a measure of the transverse beam profile. OTR offers the advantage of enabling fast single-shot beam profile measurements, and the~radiation yield scales linearly with the bunch intensity, neglecting coherent effects.

\begin{figure}[!b]
	\begin{center}
		\includegraphics[width=10cm]{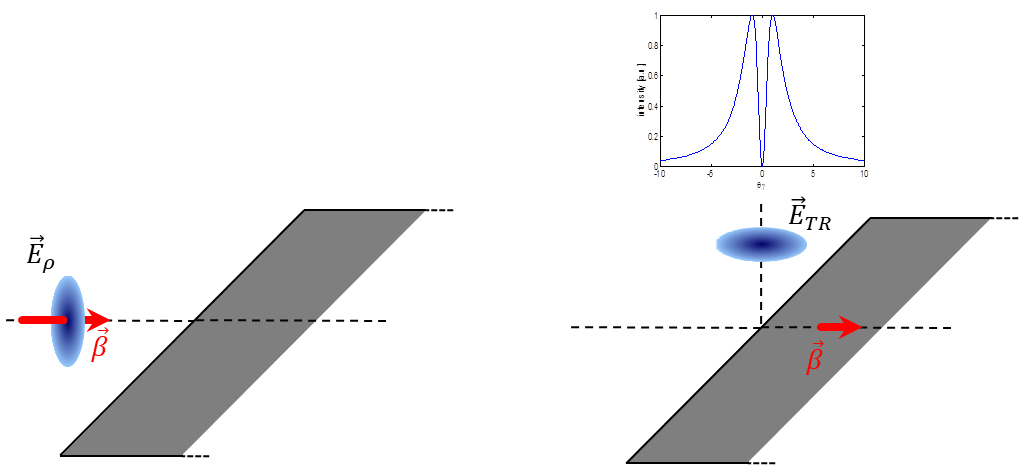}
		\caption{Illustration of the field-separation mechanism for backward OTR. An ultrarelativistic particle with a characteristic pancake-shaped field distribution traverses a metallic screen. The field is reflected at the screen surface and can be detected as radiation.}
		\label{fig:S3TR}
	\end{center}
\end{figure}
The separation mechanism for backward-emitted OTR, depicted in \Fref{fig:S3TR}, corresponds to the~direct reflection of pseudo photons at the screen surface., which acts as a mirror and is assumed to be a perfect conductor for simplicity (otherwise, Fresnel coefficients must be taken into account). In this reflection process, the virtual photons exchange momentum with the screen and are decoupled from the~charged particle, thereby being transformed into real photons (radiation) that can be detected at large distances as OTR. The reflection does not modify the field properties; therefore, the incoming virtual photons and the outgoing real photons are both described by Eq.~(\ref{eq:S3PseudoPhot}) and consequently exhibit the same angular distribution given by Eq.~(\ref{eq:S3WVang}).

Transverse beam profile imaging in electron linacs is widely based on OTR as a standard technique \cite{Fiorito94}. Studies of the imaging resolution, based on the propagation of the pseudo-photon field through the~optical system, can be found in Refs.~\cite{Castellano98,Potylitsyn06,Xiang,Kube08,Stupakov11} for various cases and examples.

\subsubsubsection{Diffraction radiation}
OTR-based beam size diagnostics have the disadvantage that they require direct interaction of the beam with a screen. Due to the high power density of modern high-brightness beams, the resulting energy deposition can lead to damage of the device. Therefore, the development of non-intercepting methods is essential. In this context, optical diffraction radiation (ODR) is an interesting candidate. This type of radiation is generated when a charged particle beam passes close to a diffracting structure such as an~edge or a slit. The underlying physics of diffraction radiation is well established in the literature, see e.g. Refs.~\cite{TerMikaelian72,Potylitsyn10} and references therein. Similar to OTR, only backward-emitted ODR is considered here, as it is more convenient for beam diagnostic applications.

\begin{figure}[!h]
	\begin{center}
		\includegraphics[width=14cm]{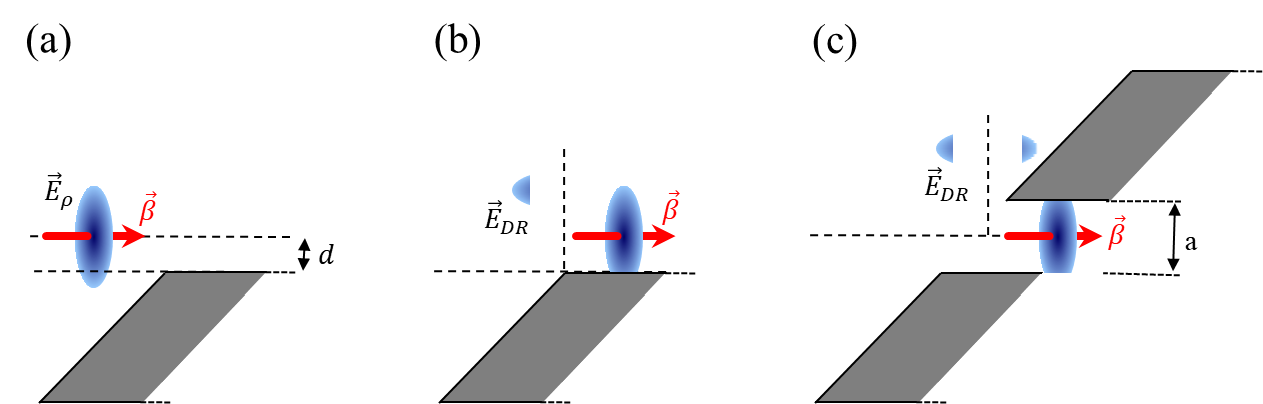}
		\caption{Illustration of the field-separation mechanism for backward ODR. An ultrarelativistic particle with a~characteristic pancake-shaped field distribution (a) passes close to a metallic edge (b) or a slit (c) in a metallic screen. Parts of the field are diffracted away and can be detected as radiation.}
		\label{fig:S3DR}
	\end{center}
\end{figure}

The mechanism of radiation generation is similar to that of OTR and is sketched in \Fref{fig:S3DR}. However, in the case of ODR, not the entire pseudo-photon field is diffracted away; only a fraction of it is released from the electron. Consequently, the ODR intensity is lower than that of OTR. Considering the~radial field extension in Eq.~(\ref{eq:S3FieldExt}), it is evident that the distance between the electron and the edge (or, equivalently, the slit size $a$ in \Fref{fig:S3DR}) should be within the range of $\rho_{ext}$ in order to efficiently generate ODR. Furthermore, in the limit $a \ll \rho_{ext}$, no distinction between ODR and OTR remains.

In principle, ODR can be generated at any type of aperture. However, the use of rectangular slit geometries is advantageous, as the mathematical description is simplified due to translational invariance with respect to one coordinate, and the slit can be considered infinitely long compared to $\rho_{ext}$. As a consequence, the beam size can be determined in only one transverse dimension from an ODR measurement.

In order to extract beam size information, the angular distribution from a slit can be used instead of the ODR image. The beam size can be inferred from a measurement of the visibility, i.e. the ratio between the maximum intensity and the intensity at the central minimum, which is smeared out due to the finite beam size. However, the ODR angular distribution is not determined by the beam size alone, but is also influenced by the beam offset with respect to the slit center and by the beam divergence. Various measurement schemes addressing these effects have been proposed, as discussed e.g. in Refs.~\cite{Fiorito01,Tasha03}. To resolve this ambiguity, the pioneering experiment in \cite{Karataev04} employed a beam with very low divergence, such that only the additional dependence on beam position had to be considered, which could be controlled by independent beam position measurements. Using this method, beam sizes down to approximately 10 $\mu$m were measured \cite{Karataev05}. Optical diffraction radiation interferometry (ODRI) is another promising technique for high-resolution beam profile measurements based on ODR \cite{Cianchi12,Cianchi14}.

\subsubsubsection{Parametric X-ray and Smith--Purcell radiation}

\begin{figure}[!h]
	\begin{center}
		\includegraphics[width=15.5cm]{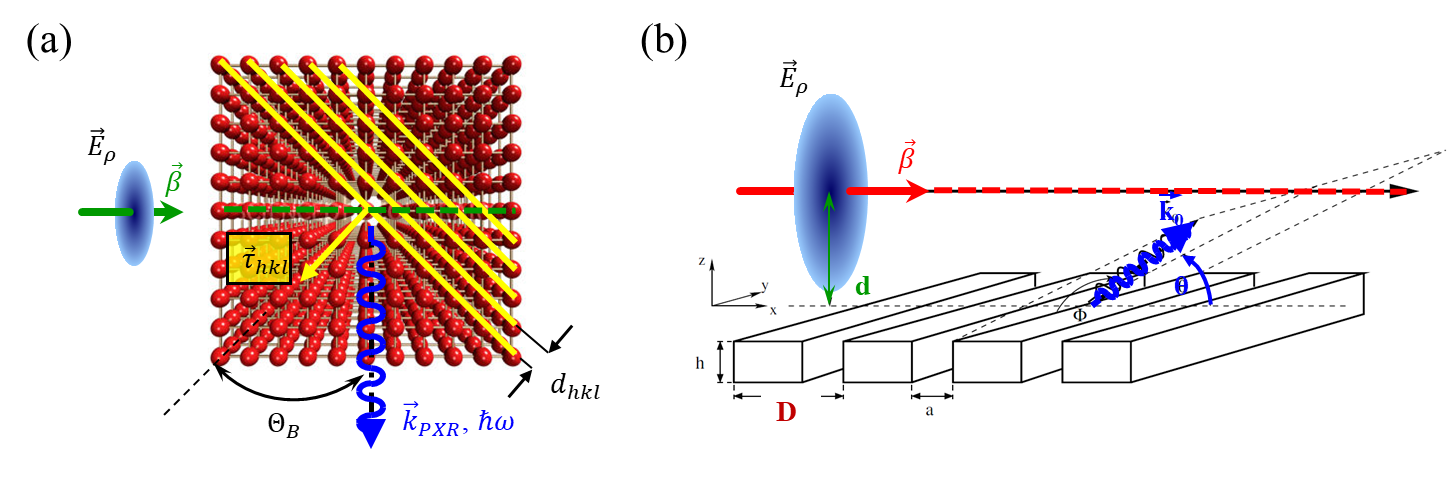}
		\caption{Illustration of the field-separation mechanisms for (a) parametric X-ray radiation (PXR) and (b) Smith–Purcell radiation (SPR). PXR can be understood as diffraction of virtual photons at crystallographic planes, while SPR corresponds to the analogous diffraction at a grating structure.}
		\label{fig:S3PXRSP}
	\end{center}
\end{figure}

Parametric X-ray radiation (PXR) is emitted when a relativistic charged particle beam traverses a crystal. The radiation process can be understood as diffraction of the virtual-photon field associated with the~particles at the crystallographic planes, see \Fref{fig:S3PXRSP}(a). As a result, radiation is emitted in directions that satisfy the Bragg condition. Due to the discrete momentum transfer $\vec{q} = \hbar\,\vec{\tau}_{hkl}$ in Eq.~(\ref{eq:S3MassShell3}) from the~crystal lattice, where $\vec{\tau}_{hkl}$ denotes a reciprocal lattice vector, PXR exhibits a line spectrum with photon energies defined by
\[
\hbar\omega_{hkl} =  \hbar c \frac{\vec{\tau}_{hkl} \cdot \vec{\beta}}{1 - \sqrt{\varepsilon} \vec{\beta} \cdot \hat{k}} \; .
\]
PXR for beam diagnostics was independently proposed in Refs.~\cite{Gogolev12,Takabayashi12}. In addition to the shorter radiation wavelength and improved potential resolution, the use of PXR is advantageous because it is emitted from crystallographic planes inside the radiator, which are typically inclined with respect to the crystal surface. This geometry allows a spatial separation from possible coherent OTR background, which is directly generated at the surface. A disadvantage is that the PXR yield is typically one to two orders of magnitude lower than that of transition radiation. Experimental studies in the context of beam instrumentation indicate that this low radiation intensity may indeed limit the practical applicability of PXR for this purpose \cite{Takabayashi12}-\cite{Kube13}.

Smith-Purcell radiation (SPR) is emitted when an electron beam passes a diffraction grating at a fixed distance close to its surface. The radiation mechanism can be understood as diffraction of the~incident pseudo-photon field at the grating structure. The grating, with period $D$, represents a one-dimensional Bravais lattice and therefore provides discrete momentum components $\vec{q} = \hbar n \frac{2\pi}{D}\hat{v}$, see Eq.~(\ref{eq:S3MassShell3}). This leads to the dispersion relation
\[
n \lambda =  D (\beta^{-1} - \cos\theta)
\]
with $n$ the diffraction order and $\theta$ the observation angle measured with respect to the grating surface and the direction of the outgoing photon, see \Fref{fig:S3PXRSP}(b).

A general overview of SPR in the context of particle beam diagnostics is given in Ref.~\cite{Kube03}. Furthermore, in Ref.~\cite{Doucas01} the use of SPR as a high-resolution position sensor for ultrarelativistic electron beams was proposed. However, the most promising application appears to be longitudinal profile diagnostics within the framework of coherent radiation techniques, see Ref.~\cite{Levefre25}.

\subsection{Interaction of the particle electromagnetic field with matter}

This type of interaction is widely used, for example, in beam loss monitoring, intercepting beam current measurements (Faraday cups), and beam profile diagnostics using wire scanners, scintillators, secondary-emission monitors, or ionization profile monitors.

In most cases, the energy deposited by the charged particles in part of the detector is used to derive information about the beam properties. Beam particles transfer part of their energy to particles in the medium, resulting in excitations through either ionization processes or excitation of optical states. At the~level of particle–particle interactions, several important interaction mechanisms can be distinguished, which can be subdivided as follows:

\begin{itemize}
	\item elastic scattering, i.e. an incident particle scatters from a target particle while the total kinetic energy of the system remains conserved;
	\item inelastic scattering, i.e. an incident particle excites a target atom to a higher electronic or nuclear state;
	\item annihilation, i.e. an incident particle collides with its corresponding antiparticle to produce new particles (e.g. \Pep \Pem $\rightarrow$ \Pgamma);
	\item bremsstrahlung emission, i.e. an incident particle is accelerated in the Coulomb field of a target nucleus and emits a photon;
	\item Cherenkov or transition radiation emission, as discussed in the previous section.
\end{itemize}

In the following, electromagnetic interaction channels relevant for beam instrumentation applications are briefly reviewed for different particle species. Again, the particle rest mass constitutes the main difference between the interaction mechanisms of various particle types. Therefore, a distinction is made between heavy particles (i.e. particles with atomic mass number $A \ge 1$, such as \Pp, $\alpha$ particles, ions, \ldots) and light particles (\Pep and \Pem).

In the following, both particle classes are discussed with respect to their energy loss and range in matter.

\subsubsection{Interaction of heavy charged particles}

Heavy charged particles interact with surrounding matter through two main electromagnetic channels. The first is classical Rutherford (Coulomb) scattering, an elastic process describing the interaction between an incident particle and a target nucleus via the Coulomb force. However, this type of interaction is of limited relevance for particle beam instrumentation and will not be considered further.

The second mechanism is commonly summarized as the \emph{passage of particles through matter} and comprises a variety of electronic and nuclear processes through which a charged particle interacts with the medium. The net effect of these individual interactions is a gradual reduction of the primary particle’s energy. Although the underlying microscopic processes are complex, the average energy loss can be described with good accuracy using semi-empirical relations. These relations are of central importance for beam instrumentation and will be discussed in the following.

As a starting point, the energy transfer from a projectile particle to a target atom is considered. This energy transfer is dominated by elastic collisions with atomic shell electrons.
\begin{figure}[!t]
	\begin{center}
		\includegraphics[width=11cm]{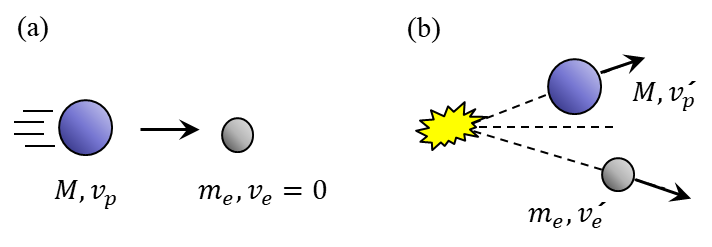}
		\caption{Illustration of the kinematics of a head-on collision between a beam particle and a stationary shell electron: (a) before and (b) after the collision.}
		\label{fig:S3coll}
	\end{center}
\end{figure}
In the present case, the projectile is a beam particle of mass $M$ moving with velocity $v_p$, while the target is an atomic shell electron of mass $m_e$ initially at rest, see \Fref{fig:S3coll}. After the collision, the particles have velocities $v_p'$ and $v_e'$, respectively. The maximum energy transfer occurs for head-on collisions.

Considering momentum and energy conservation for non-relativistic particle motion, the maximum relative energy transfer $\Delta E_{max}$ can be written as
\begin{equation}\label{eq:S3coll}
	\frac{\Delta E_{max}}{T_{kin}} = 4 \, \frac{m_e \, M}{(m_e + M)^2}
	\quad \xrightarrow[M \gg m_e]{} \quad 4 \; \frac{m_e}{M}
\end{equation}
with $T_{kin} = \frac{M}{2}v_p^2$ the non-relativistic kinetic energy of the projectile. For example, for a proton beam with $M = 1836\,m_e$, the maximum relative energy transfer amounts to $\Delta E_{max}/T_{kin} \approx 1/500$, which is a very small value. In a single collision, the beam particle therefore transfers only a small fraction of its energy to the target, and as a consequence its trajectory is only weakly affected. Thus, the beam particle propagates through matter along an almost straight path.

\subsubsubsection{Energy loss of heavy charged particles}

The classical non-relativistic formula for the energy loss was derived by Niels Bohr in 1913 \cite{Bohr13}. His derivation provides a clear and intuitive description of how the electromagnetic field of the particle is involved and will be briefly outlined.

\begin{figure}[!t]
	\begin{center}
		\includegraphics[width=13.5cm]{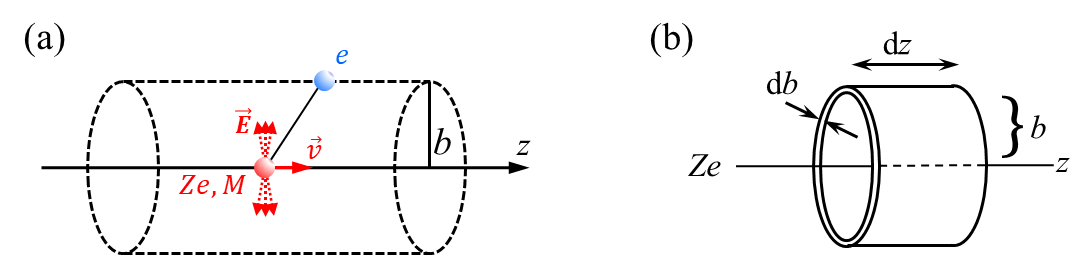}
		\caption{Illustration of the geometry used in the derivation of the classical energy loss of heavy charged particles according to Niels Bohr \cite{Bohr13}.}
		\label{fig:S3Eloss}
	\end{center}
\end{figure}

A beam particle with charge $Ze$ and mass $M$ is considered to move with velocity $\vec{v} = v,\hat{e}_z$ through a medium with electron density $n$, see \Fref{fig:S3Eloss}(a). It passes a shell electron at an impact parameter $b$, which is assumed to be unbound and initially at rest. Due to the Lorentz-contracted transverse electric field of the particle, a transverse momentum transfer is imparted to the shell electron in the form
\[
\Delta \vec{p}_{\bot} = \int \mathrm{d}t \, \vec{F}_{\bot} = \int \mathrm{d}z \, \vec{F}_{\bot} \, \frac{\mathrm{d}t}{\mathrm{d}z} = \int \vec{F}_{\bot} \frac{\mathrm{d}z}{v} = e \int \vec{E}_{\bot} \frac{\mathrm{d}z}{v}  \; .
\]
The longitudinal momentum transfer $\Delta\vec{p}_{\parallel}$ averages to zero due to symmetry considerations. Applying Gauss’s flux theorem, Eq.~(\ref{eq:S2gauss1}), yields an expression for the field
\[
\int_S \vec{E} \cdot \mathrm{d}\vec{S} = \int \vec{E}_{\bot} \cdot 2 \pi b \, \mathrm{d}z = \frac{Ze}{\varepsilon_0} \qquad\qquad \Rightarrow \qquad \int \vec{E}_{\bot} \mathrm{d}z = \frac{Ze}{2 \pi b \varepsilon_0}
\]
such that the momentum transfer becomes
\[
\Delta \vec{p}_{\bot} = \frac{Ze^2}{2 \pi b v \varepsilon_0} \; .
\]
For non-relativistic motion, the energy transferred to a single shell electron located at a distance $b$ from the particle trajectory can be written as
\[
\Delta E(b) = \frac{\Delta \vec{p}^{~2}_{\bot}}{2\,m_e} \quad = \quad \frac{Z^2 e^4}{8 \pi^2 \varepsilon_0^2 b^2 m_e v^2} \; .
\]
In order to obtain an expression for the total energy loss, an integration over all electrons in the medium must be performed. As illustrated in \Fref{fig:S3Eloss}(b), a cylindrical shell containing $N_e$ electrons is considered, with $N_e = n \, 2 \pi b \, \mathrm{d}b \, \mathrm{d}z$, $n$ denotes the electron density of the medium. The energy loss $\mathrm{d}E$ per path length $\mathrm{d}z$ for electrons located between $b$ and $b+\mathrm{d}b$ is then given by
\[
-\mathrm{d}E(b) = \frac{\Delta p^2_{\bot}}{2\,m_e} \, N_e \quad = \quad \frac{Z^2 e^4}{4 \pi \varepsilon_0^2 m_e v^2} \, n \, \frac{\mathrm{d}b}{b} \, \mathrm{d}z
\]
which results in
\begin{equation}\label{eq:S3Bohr}
	-\frac{\mathrm{d}E}{\mathrm{d}z} = \frac{Z^2 e^4}{4 \pi \varepsilon_0^2 m_e v^2} \, n \int\limits_{b_{min}}^{b_{max}} \, \frac{\mathrm{d}b}{b} \quad = 
	\quad  4 \pi N_A r_e^2 m_ec^2 \frac{Z_t}{A_t} \, \rho_t \frac{Z^2}{\beta^2} \ln \left(\frac{b_{max}}{b_{min}}\right) \; .
\end{equation}
In the equation above, the electron density $n$ was expressed in terms of the target material properties according to $n = N_A \, \rho_t \, \frac{Z_t}{A_t}$ where $N_A$ denotes Avogadro’s number. Furthermore, the classical electron radius $r_e$ was introduced.

In the literature, different assumptions for the impact-parameter limits $b_{min}$ and $b_{\mathrm{max}}$ can be found. For example, $b_{min}$ can be estimated from the uncertainty principle, assuming that impact parameters below the electron de Broglie wavelength are not relevant ($b_{min} = \lambda_e$). Likewise, $b_{max}$ can be derived from the principle of adiabatic invariance, i.e. from the assumption that the interaction time must be shorter than the electron revolution period in order to allow significant energy transfer. However, this discussion will not be pursued further here. Instead, the mean energy loss per unit path length according to Bethe \cite{Bethe30,Bethe32}, derived quantum mechanically using the first-order Born approximation, is quoted below in the form published by the \emph{Particle Data Group} \cite{PDG18}
\begin{equation}\label{eq:S3BBloch}
	\left\langle -\frac{\mathrm{d}E}{\mathrm{d}z}\right\rangle  = 4 \pi N_A \, r_e^2 \, m_e c^2 \, \frac{Z_t}{A_t} \, \rho_t \, \frac{Z^2}{\beta^2} \,
	\left[ \frac{1}{2}
	\ln\frac{2 m_e c^2 \beta^2 \gamma^2 W_{max}}{I^2} - \beta^2 - \frac{\delta(\beta\gamma)}{2}
	\right]
\end{equation}
with $I$ the mean excitation (ionization) potential of the medium, and the maximum energy transfer in a~single collision
\begin{equation}\label{eq:S3Wmax}
	W_{max} = \frac{2 m_e c^2 \beta^2 \gamma^2}{1 + 2\gamma\frac{m_e}{M} + (\frac{m_e}{M})^2} \; .
\end{equation}
It should be noted that in the literature the low-energy approximation for the maximum energy transfer, $W'_{max} = 2 m_e c^2 \beta^2 \gamma^2$, is often quoted instead of Eq.~(\ref{eq:S3Wmax}), which is valid in the case $2 \gamma m_e \ll M$. Using this expression in place of $W_{max}$, Eq.~(\ref{eq:S3BBloch}) can be written in a form commonly found in textbooks, see e.g. Refs.~\cite{Jackson99,Ahmed15}. Furthermore, the function $\delta(\beta\gamma)$ describes the \emph{density-effect} correction to the~ionization energy loss, which becomes important at high beam energies. It arises from the polarization of the~medium, leading to a screening of the particle’s electric field; see e.g. \cite{Sternheimer84}. Additional correction terms (Barkas-Andersen-Bloch corrections) are recommended for the low-energy region in Ref.~\cite{ICRU49}, but are not discussed here.

Comparing Eqs.~(\ref{eq:S3Bohr})~and~(\ref{eq:S3BBloch}), one can see that the general structure of both expressions is rather similar. They depend on fundamental constants ($N_A$: Avogadro’s number, $m_e c^2$: electron rest mass, $r_e$: classical electron radius), on target material properties ($\rho_t$: material density, $A_t$, $Z_t$: atomic mass and atomic number, $I$: mean excitation energy, $\delta$: density-effect correction), and on beam particle properties ($Z$: projectile charge, $\beta = v/c$: reduced particle velocity), but not explicitly on the projectile mass $M$.

Equation~(\ref{eq:S3BBloch}) is referred to as the \emph{Bethe} or \emph{Bethe-Bloch} equation. The negative sign indicates that the particle loses energy. Instead of the energy loss (which will be denoted in the following as $-\frac{\mathrm{d}E}{\mathrm{d}x}$, in accordance with common notation, rather than $-\frac{\mathrm{d}E}{\mathrm{d}z}$), the term stopping power $S = -\frac{\mathrm{d}E}{\mathrm{d}x}$ is widely used. This concept includes not only collision (electronic) energy losses but also contributions from radiation and nuclear interactions.
However, unless stated otherwise, stopping power in the following refers to the~collision losses described by Eq.~(\ref{eq:S3BBloch}).

\begin{figure}[!t]
	\begin{center}
		\includegraphics[width=14.5cm]{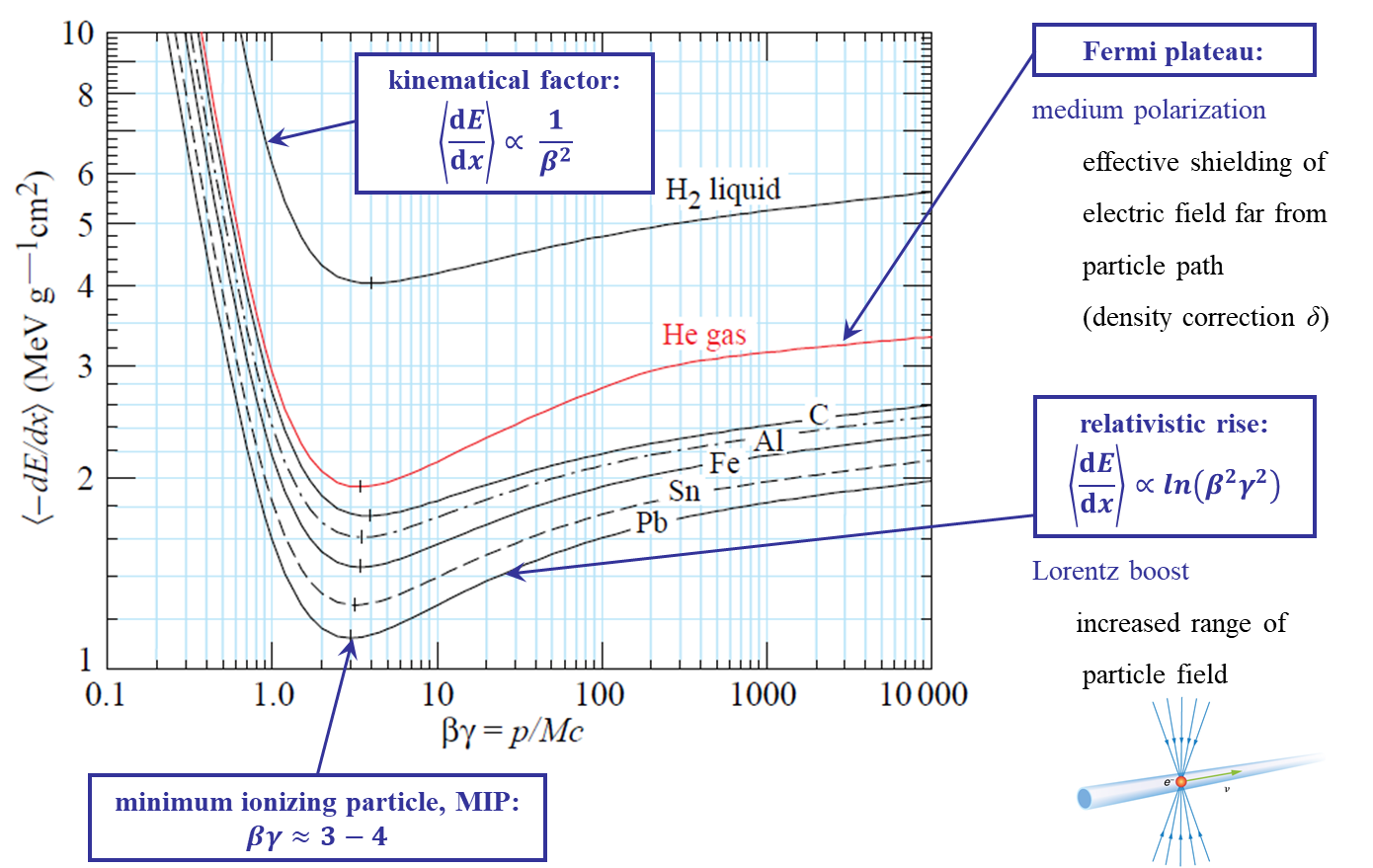}
		\caption{Calculated mass collision stopping power of heavy charged particles for different materials. The four kinematic regions of $S_{col}$ are highlighted. Underlying figure taken from \cite{PDG18}.}
		\label{fig:S3BB}
	\end{center}
\end{figure}

It is common practice to divide Eq.~(\ref{eq:S3BBloch}) by the target density $\rho_t$ and to define the resulting quantity as the \emph{mass collision stopping power}, with units $[\mathrm{MeV},\mathrm{g}^{-1},\mathrm{cm}^2]$. Figure~\ref{fig:S3BB} shows the mass collision stopping power for various materials. Neglecting the density-effect correction, the general shape of these curves is mainly characterized by the dependence
\[
S \propto \frac{Z_t}{A_t} \, \frac{Z^2}{\beta^2} \ln(a \beta^2 \gamma^2)
\]
with $a$ being a proportionality factor. While $\frac{Z_t}{A_t} \approx 0.5$ for most common materials, the dependence of the~mass stopping power on the target material properties is rather weak. As can be seen in \Fref{fig:S3BB}, the~mass collision stopping power can be divided into four regions:
\begin{itemize}
	\item At small $\beta\gamma$, the stopping power decreases rapidly because it is dominated by the kinematic factor $\beta^{-2}$ (more precisely $\beta^{-5/3}$), as described by the Bohr model, see Eq.~(\ref{eq:S3Bohr}). The reason is that slower particles interact with the electric field over a longer time, resulting in larger energy losses.	
	\item At $\beta\gamma \approx 3-4$, the stopping power reaches a minimum in ionization. Particles in this region are referred to as \emph{minimum ionizing particles} (MIPs). Since the stopping power depends only weakly on the absorber material, the corresponding energy loss is typically estimated to be about $\sim 2~\mathrm{MeV}\,\mathrm{g}^{-1}\,\mathrm{cm}^2$.	
	\item At larger $\beta\gamma$, the curve is dominated by the relativistic rise $\propto \ln(\beta^2\gamma^2)$. This is caused by the~increase of the transverse electric field due to the Lorentz boost, Eq.~(\ref{eq:S2CoulField}), leading to enhanced contributions from larger impact parameters $b$.
	\item The so-called \emph{Fermi plateau} at high $\beta\gamma$ is related to the density-effect correction of the target medium. The polarization of the medium by the projectile’s electric field leads to an effective shielding at large distances from the particle trajectory. As a consequence, long-range contributions to the relativistic rise are suppressed.
\end{itemize}

\subsubsubsection{Particle range}

Besides energy loss, the range of particles in matter is an important consideration when designing interceptive instruments for beam diagnostics. As discussed in the previous section, the mean energy loss due to ionization and excitation is well described by Eq.~(\ref{eq:S3BBloch}) for all charged particles. The only exception is the interaction of \Pepm beams with matter, which will be discussed in the following section.

The particle range is defined as the average distance a heavy charged particle travels in matter. Energy loss is a statistical process, and as shown in Eq.~(\ref{eq:S3coll}), heavy particles lose only a small fraction of their energy in collisions with the shell electrons of the target material. Consequently, they undergo only slight deflections when scattered by atomic electrons and therefore travel along nearly straight trajectories through the target. Because the energy transferred from the beam particle to the material is small and gradual, the passage of the particle through matter can be treated as a continuous slowing-down process.

In the \emph{Continuous Slowing Down Approximation} (CSDA), the range traveled by a particle beam in a medium is obtained by integrating the inverse stopping power over the kinetic energy $T$
\begin{equation}\label{eq:S3csda}
	r_{\mathrm{CSDA}} = \int\limits_0^T \mathrm{d}T \left[-\frac{\mathrm{d}E}{\mathrm{d}x}(T)\right]^{-1} .
\end{equation}
The CSDA range provides a very good approximation of the average path length traveled by a charged particle as it slows down to rest.
\begin{figure}[!t]
	\begin{center}
		\includegraphics[width=14.5cm]{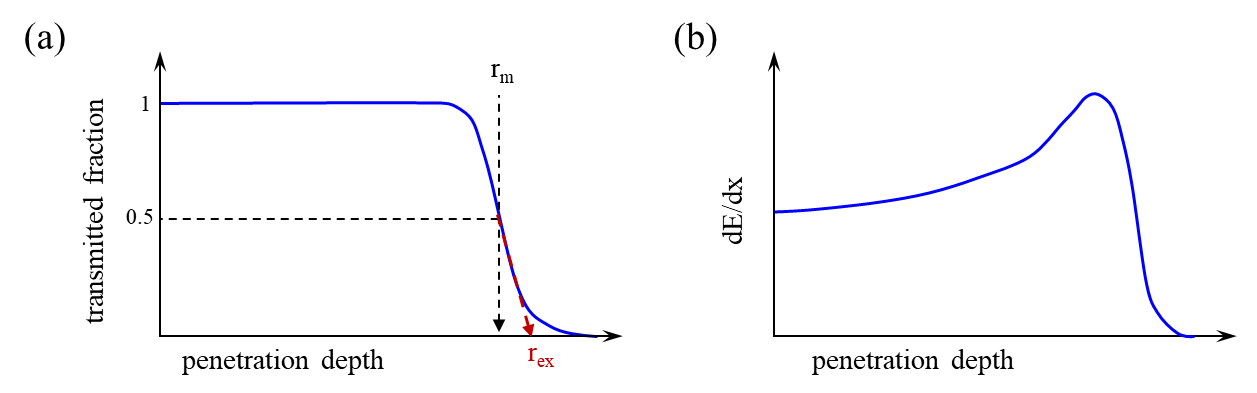}
		\caption{(a) Sketch of the transmission probability for normally incident heavy charged particles impinging on a target. The definitions of the mean range $r_m$ and the extrapolated range $r_{ex}$ are also indicated. (b) Illustration of the~energy dissipation as a function of particle penetration depth. The pronounced increase in local energy deposition shortly before heavy charged particles come to rest is known as the Bragg peak.}
		\label{fig:S3range}
	\end{center}
\end{figure}
In Equation~(\ref{eq:S3csda}), it is assumed that the energy-loss rate at every point along the particle track is equal to the total stopping power; fluctuations in the energy loss are neglected.

Besides $r_{CSDA}$, other measures of the particle range are also commonly used. Since energy-loss processes are statistical in nature, the number of collisions required to bring a particle to rest within the~medium varies slightly from particle to particle. Consequently, the range exhibits a small spread, known as range straggling, which is usually a minor effect. For example, for 100\UMeV{} protons in biological material, the straggling amounts to approximately 1\%. As illustrated in \Fref{fig:S3range}(a), the mean range $r_m$ is defined as the penetration depth at which half of the projectile particles have been stopped.

The extrapolated range $r_{ex}$, also shown in the figure, is commonly defined as the penetration depth at which the extrapolation of the nearly linear, steeply descending portion of the transmission curve intersects the $x$-axis. In some cases, however, this linear region cannot be clearly identified. A~more general definition of $r_{ex}$ is therefore taken as the intersection with the $x$-axis of the tangent at the point of steepest descent of the transmission curve \cite{Tabata02}.

Due to this ambiguity in the definition of the range, a number of experimentalists have resorted to direct measurements and to modelling the range based on experimental results. The Bragg-Kleeman rule, for example, allows one to estimate the range of a particle in a given medium if its range in another medium is known \cite{BK05},
\[
\frac{r_1}{r_2} = \frac{\rho_2}{\rho_1} \sqrt{\frac{A_1}{A_2}}
\]
with $\rho_i$ denoting the density and $A_i$ the atomic mass number of the respective media.

For comparison, \Fref{fig:S3range}(b) shows the energy loss (stopping power) as a function of penetration depth. As can be seen, a peak occurs shortly before the projectile particles come to rest, i.e. when they have already lost a significant fraction of their energy due to ionization losses. This so-called \emph{Bragg peak} originates from the kinematic factor $\beta^{-2}$ in the Bohr and Bethe–Bloch equations: the lower the particle velocity (and hence energy), the longer the interaction time with the electric field of the target atoms, resulting in increased energy loss. The ability to produce such a highly localized energy deposition is exploited, for example, in particle therapy of cancer, where the dose from light ion beams can be concentrated on the tumour region while minimizing exposure to surrounding healthy tissue \cite{Durante16}.

\subsubsection{Interaction of electrons and positrons}

In the case of \Pepm beams, the situation is quite different. Due to the relatively small rest mass energy of $m_0c^2 = 0.511\UMeV$, relativistic effects must be taken into account in order to obtain meaningful results. In addition, large energy transfers to the shell electrons of the target are possible. For better understanding, the simple example of energy transfer in a head-on collision for non-relativistic particle motion from Eq.~(\ref{eq:S3coll}) is considered, but now with projectile and target electron having the same mass. This yields
\[
\frac{\Delta E_{max}}{T_{kin}} = 4 \, \frac{m_e \, M}{(m_e + M)^2}
\quad \xrightarrow[M = m_e]{} \quad 1 \; ,
\]
i.e. in a single collision, electrons and positrons can transfer their entire kinetic energy to the target.

Several interesting consequences follow, particularly for electron beams. Since the incident beam electron and the target electron are indistinguishable particles, it is convention to assign the post-collision particle with the higher energy to the original beam electron. As a result, the maximum energy transfer experienced by a beam electron in a single collision corresponds to half of its initial kinetic energy, $T_{kin}/2$. In contrast, for a positron beam, target electrons and beam particles remain clearly distinguishable after the collision, and the maximum possible energy transfer equals the initial kinetic energy $T_{kin}$. Consequently, the energy loss behaviour of electrons and positrons differs.

Furthermore, due to the large energy transfer possible in single collisions, significant angular deflections from the initial trajectory can occur. As a consequence, \Pepm trajectories exhibit a more strongly curved or tortuous shape compared to those of heavy charged particles.

Finally, owing to the small rest mass energy, radiative losses due to Bremsstrahlung emission must also be taken into account.
\begin{figure}[!h]
	\begin{center}
		\includegraphics[width=13.cm]{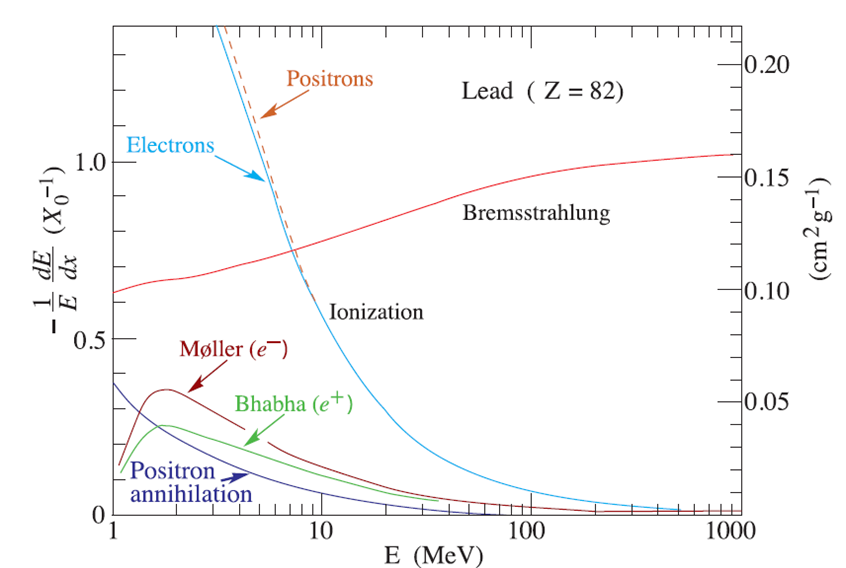}
		\caption{Fractional energy loss per radiation length in lead as a function of electron or positron energy. Figure adapted from \cite{PDG18}.}
		\label{fig:S3emode}
	\end{center}
\end{figure}

Below, the different interaction modes of \Pepm are briefly summarized at the level of particle-particle interactions. In addition, they are shown in \Fref{fig:S3emode} as a function of particle energy.
\begin{itemize}
	\item Ionization losses, which include distant collisions with small energy transfer. This interaction channel is comparable to the losses described by Eq.~(\ref{eq:S3BBloch}).
	\item M{\o}ller scattering: this process includes close-collision events, i.e. interactions with large energy transfer, and takes into account relativistic, spin, and exchange effects. The beam particle scatters off an identical particle species, i.e. \Pepm $\rightarrow$ \Pepm. Since atomic shells of target atoms do not contain positrons, M{\o}ller scattering occurs only for electron beams.
	\item Bhabha scattering: this process is analogous to M{\o}ller scattering, but involves scattering between a particle and its antiparticle, \Pepm $\rightarrow$ \Pemp. By the same argument as above, Bhabha scattering occurs only for positron beams.
	\item Electron-positron annihilation, i.e. annihilation between a particle and its antiparticle with the~production of new particles. In the case of \Pepm annihilation, the primary final state is typically a \Pphoton, while at higher energies production of \PZ bosons and other states becomes possible. Again, annihilation as a primary process occurs only for positron beams.
	\item Bremsstrahlung emission: this refers to the process in which beam particles, decelerated in the~Coulomb field of a target nucleus, emit electromagnetic radiation.
\end{itemize}
From this brief overview, it can be concluded that different interaction mechanisms exist for electron and positron beams; consequently, their energy loss in matter differs, as also shown in \Fref{fig:S3emode}. However, the stopping powers of both particle species are not dramatically different. In addition, \Fref{fig:S3emode} illustrates that ionization losses (collision stopping power $S_{col}$) dominate at low particle energies, whereas radiative losses due to Bremsstrahlung emission (radiative stopping power $S_{rad}$) become the dominant process at higher beam energies.

Following \cite{ICRU37}, the mass collision stopping power for electrons and positrons is expressed as
\begin{equation}\label{eq:S3Scol}
	S_{col}^{\mp} = \left\langle -\frac{1}{\rho_t}\,\frac{\mathrm{d}E}{\mathrm{d}x}\right\rangle  = 4 \pi N_A \, r_e^2 \, m_e c^2 \, \frac{Z_t}{A_t} \, \frac{1}{\beta^2} \,
	\left[\ln\left(\frac{T}{I}\right) + \frac{1}{2} \ln\left(1 + \frac{\tau}{2}\right) + F^{\mp}(\tau) - \frac{\delta(\beta\gamma)}{2}
	\right]
\end{equation}
with $T$ the kinetic particle energy, $\tau = \frac{T}{m_ec^2}$ the normalized kinetic energy, and
\begin{align*}
	F^-(\tau) & = \frac{1-\beta^2}{2} \, \left[1 + \frac{\tau^2}{8} - (2\tau + 1) \, \ln 2\right] & \text{for electrons,}\\
	F^+(\tau) & = \ln 2 - \frac{\beta^2}{24} \, \left[23 + \frac{14}{\tau + 2} + \frac{10}{(\tau + 2)^2} + \frac{4}{(\tau + 2)^3} \right] & \text{for positrons.}
\end{align*}
The remaining parameters are the same as in Eq.~(\ref{eq:S3BBloch}). Equation~(\ref{eq:S3Scol}) not only includes inelastic impact ionization but also other scattering mechanisms, such as M{\o}ller and Bhabha scattering.

High-energy electrons and positrons predominantly lose energy in matter through Bremsstrahlung emission, which is typically described within the framework of quantum electrodynamics. The first relativistic quantum-mechanical treatment was developed by Bethe and Heitler in the Born approximation, using free-particle wave functions and treating the interaction to first order in Z (the so-called Bethe–Heitler theory) \cite{BH34}. Subsequent developments introduced various corrections to the Born approximation, accounting for atomic screening and Coulomb effects that were not included in the original formulation \cite{Koch59}, see also the review \cite{Tsai74}. In the high-energy approximation, the radiation losses due to Bremsstrahlung emission in the screened nuclear field are expressed as \cite{Potylitsyn11}
\begin{eqnarray}\label{eq:S3Srad}
	S_{rad} & = & \left\langle -\frac{1}{\rho_t}\,\frac{\mathrm{d}E}{\mathrm{d}x}\right\rangle =  \frac{1}{X_0} E \\
	\mathrm{with} && X_0^{-1} = 4 \alpha N_A  \Big( \underbrace{\frac{e^2}{4 \pi \varepsilon_0 m c^2}}_{r_e} \Big)^2 \, \frac{Z_t (Z_t + 1)}{A_t} \, \ln\left(\frac{183}{Z_t^{1/3}}\right) \, \left[1 + 0.12 \left(\frac{Z}{82}\right)^2\right] \; . \nonumber
\end{eqnarray}
The parameter $X_0$ is called the \emph{radiation length} and plays an important role in describing \Pepm and photon energy losses in matter due to Bremsstrahlung and pair production. It is usually expressed in terms of the target density $\rho_t$ and given in units of [g/cm$^2$]. Besides the expression given above for $X_0$, various alternative formulations can be found in the literature, see, e.g., Refs.~\cite{PDG18,Tsai74}, as well as the engineering approximation
\[
X_0 = 716.4 \; \mathrm{g \, cm^{-2}} \; \frac{A}{Z_t (Z_t + 1) \ln\frac{287}{\sqrt{Z_t}}} \; 
\]
according to \cite{Eidelman04}. Inspecting Eq.~(\ref{eq:S3Srad}), it can be recognized as a simple differential equation with the~solution
\[
E(x) = E(0) e^{-x/X_0}
\]
for the energy of electrons and positrons emitting Bremsstrahlung while traversing a thin target of thickness $x$. From the general form of the radiative stopping power
\[
S_{rad} \propto Z_t^2 \frac{E}{m^2}
\]
according to Eq.~(\ref{eq:S3Srad}), it is evident that radiative losses become particularly significant for small particle masses $m$ and high projectile energies $E$. Consequently, Bremsstrahlung emission is strongly suppressed for all charged particles except \Pepm beams.

Furthermore, a comparison between $S_{col}$ in Eq.~(\ref{eq:S3Scol}) and $S_{rad}$ shows that collisional losses scale approximately as $\propto \ln E$, whereas radiative losses scale as $\propto E$. Thus, at sufficiently high energies, $S_{rad}$ dominates, as already concluded from \Fref{fig:S3emode}.

The energy at which both loss mechanisms become equal is called the \emph{critical energy} $E_c$, defined by the condition $S_{col}(E_c) \stackrel{!}{=} S_{rad}(E_c)$. The critical energy is sometimes used to compare material properties with respect to particle energy loss. Different approximations can be found in the literature; see, e.g., the definition in Ref.~\cite{Berger64},
\begin{align*}
	E_c & = \frac{610\UMeV}{Z_t + 1.24} & \text{for solids and liquids,}\\
	& = \frac{710\UMeV}{Z_t + 0.92} & \text{for gases.}
\end{align*}

\begin{figure}[!b]
	\begin{center}
		\includegraphics[width=16.cm]{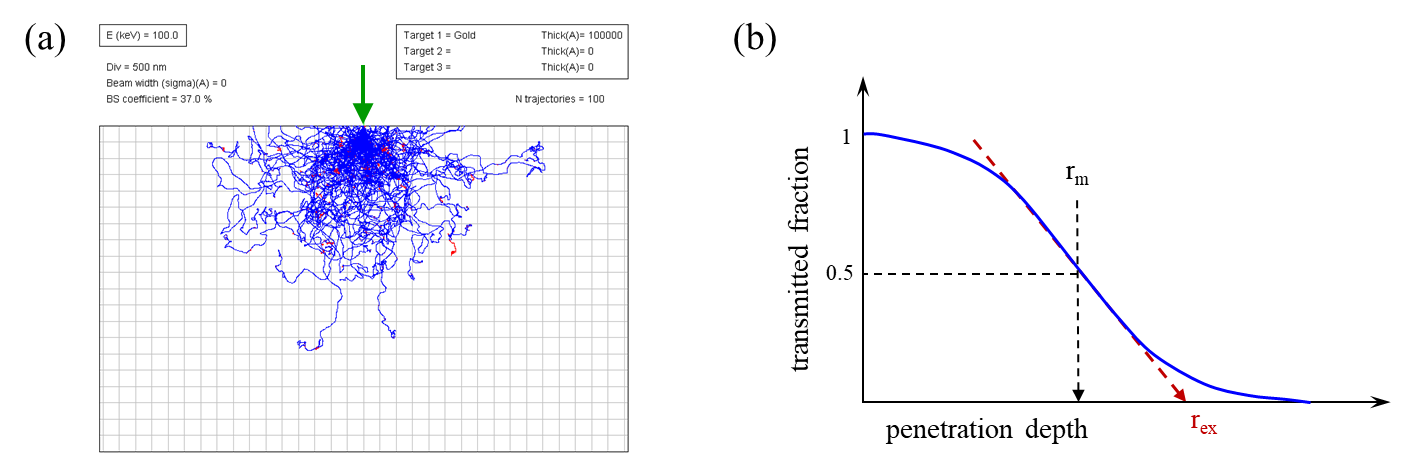}
		\caption{(a) Simulated electron trajectories for a 100\UkeV{} pencil-like \Pem beam impinging on a \Unit{10}{$\mu$m} thick gold target. The incoming beam is shown in green, primary electron trajectories in blue, and secondary electrons in red. The simulation was performed using the \emph{EISS} Monte Carlo simulator from \cite{eiss}. (b) Sketch of the transmission probability for normally incident \Pepm impinging on a target. The range definitions are the same as in \Fref{fig:S3range}(a).}
		\label{fig:S3eRange}
	\end{center}
\end{figure}
In contrast to heavy charged particles, the range of \Pepm is difficult to describe mathematically. The~primary reason is that the particle trajectory can no longer be approximated as a straight line. Due to their low mass, electrons and positrons undergo large angular deviations from scattering, and a non-negligible fraction of their kinetic energy may be lost in single collisions. As a result, both penetration depth and path length become stochastic quantities, and \Pepm beams exhibit pronounced range straggling. The example shown in \Fref{fig:S3eRange}(a) illustrates this behaviour. Different trajectories were simulated for a~100\UkeV{} pencil-like electron beam impinging on a gold target. Figure~\ref{fig:S3eRange}(b) shows a sketch of the corresponding range distribution. In contrast to heavy charged particles, as illustrated in \Fref{fig:S3range}(a), some electrons are stopped immediately after entering the target surface, while their number decreases continuously with increasing depth.
\begin{figure}[!t]
	\begin{center}
		\includegraphics[width=10.cm]{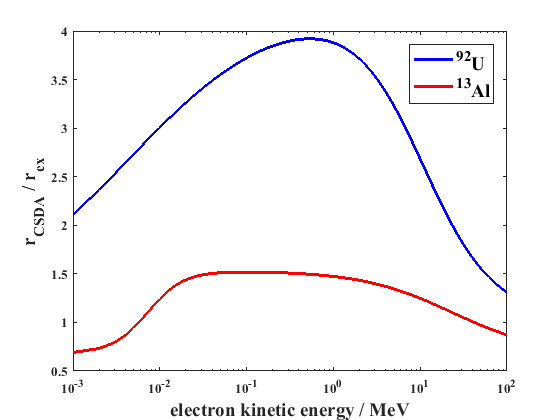}
		\caption{Comparison of the extrapolated range $r_{ex}$ and the CSDA range $r_{CSDA}$ for $^{92}$U and $^{13}$Al as target materials, plotted as a function of the electron kinetic energy. As can be seen, the CSDA range typically yields larger values for the penetration depth. The calculation was performed according to \cite{Tabata96}.}
		\label{fig:S3eRange2}
	\end{center}
\end{figure}
In addition, the same range definitions as for heavy charged particles are indicated in \Fref{fig:S3eRange}(b). A large discrepancy between the mean range $r_m$ and the extrapolated range $r_{ex}$ is observed, making it unclear which definition is most appropriate. Besides the definitions mentioned above, various alternatives exist in the literature, such as the maximum range, median range, transmission range, or CSDA range; see, e.g., \cite{Iskef83}. The CSDA range given in Eq.~(\ref{eq:S3csda}), which is commonly used for heavy charged particles, must be evaluated using the total stopping power $S_{tot} = S_{col} + S_{rad}$ in the~case of \Pepm beams. However, it generally overestimates the penetration depth, as can be seen from the~comparison in \Fref{fig:S3eRange2}, calculated according to \cite{Tabata96}. One of the most widely used range definitions is the extrapolated range $r_{ex}$; parametrizations can be found, for example, in Refs.~\cite{Inguimbert16,Tabata96}.

Due to the ambiguity in particle range definitions, and similar to the situation for heavy charged particle beams, a number of authors have proposed empirical range-energy relations describing the \Pepm extrapolated range in various materials, predominantly for low-energy beams. Examples of this type of parametrization can be found in Refs.~\cite{Katz52,Kobetich69}.

As can be seen from this compilation, the way heavy charged particles and light leptons interact with matter differs significantly, and the semi-empirical equations required for calculating energy losses and ranges are rather cumbersome. Fortunately, freely accessible stopping power and range tables for electrons, protons, and He ions are available \cite{NIST}. These are based on Refs.~\cite{ICRU49,ICRU37} and allow for rapid calculations of energy losses and CSDA ranges. However, the discussion above has shown that some definitions are not fully consistent, particularly for the \Pepm range, due to the large range straggling. It should be emphasized that the semi-empirical expressions and parametrizations discussed so far are suitable for obtaining a first-order understanding. If a more detailed and accurate description is required, Monte Carlo-based simulation tools are recommended, such as Geant4 \cite{GEANT4a,GEANT4b,GEANT4c}, FLUKA \cite{FLUKAa,FLUKAb}, or EGS5 \cite{EGS}. Nowadays, the study of particle–matter interactions is largely based on simulation toolkits, and depending on the specific problem and the strategy of a given laboratory, an appropriate code should be selected, each offering its own advantages and limitations.

\subsection{Interaction of external electromagnetic fields with charged particles}

The final measurement principle introduced at the beginning of this chapter is the interaction of external electromagnetic fields with charged particles. This approach is used less frequently, with applications primarily in bunch length and transverse beam profile measurements. On the one hand, external electromagnetic fields can serve as a signal source, for example when laser photons are scattered by beam particles to scan the beam profile. On the other hand, external fields can be used to manipulate the beam prior to a subsequent measurement. Such manipulation may involve atomic excitation of an ion beam or the application of an external electromagnetic force acting on the charged particle beam. Both variants are briefly described in the following.

\subsubsection{External electromagnetic fields as a signal source}

\begin{figure}[!h]
	\begin{center}
		\includegraphics[width=15.cm]{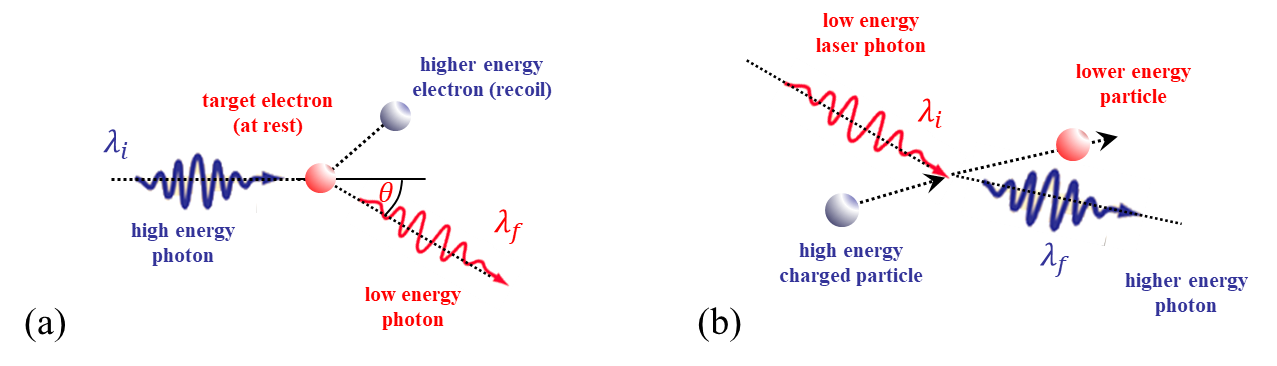}
		\caption{Schematic illustration of (a) the classical Compton effect and (b) the inverse Compton effect.}
		\label{fig:S3Compton}
	\end{center}
\end{figure}

The inelastic scattering of photons by charged particles is known as the \emph{Compton effect}. In classical Compton scattering, photons are assumed to scatter from a \emph{quasi-free} atomic shell electron,
\[
\Pgamma + \mathrm{atom} \quad \longrightarrow \quad \Pgamma + \Pem + \mathrm{ion^-} \; ,
\]
where the photon energy is large compared to the electron binding energy. During the inelastic scattering process, schematically illustrated in \Fref{fig:S3Compton}(a), the photon is deflected and its wavelength changes due to energy transfer; that is, the photon loses energy while the electron gains recoil energy.

The Compton differential cross section is described by the Klein-Nishina formula
\cite{KleinNishina29}
\begin{equation}\label{eq:S3KNishina}
	\frac{\mathrm{d}\sigma_c}{\mathrm{d}\Omega} = \frac{1}{2} \,
	\Big( \underbrace{\frac{e^2}{4 \pi \varepsilon_0 m c^2}}_{r_e} \Big)^2 \,
	\left\lbrace\frac{1}{1 + \varepsilon (1 - \cos\theta)} \right\rbrace^2 \,
	\left[ 1 + \cos^2\theta + \frac{\varepsilon^2 (1 - \cos\theta)^2}{1 + \varepsilon (1 - \cos\theta)} \right] 
\end{equation}
with $\varepsilon = \frac{\hbar\omega}{mc^2}$ the incident photon energy normalized to the particle rest mass, and $\theta$ the polar angle as defined in \Fref{fig:S3Compton}(a). As can be seen from Eq.~(\ref{eq:S3KNishina}), the cross section scales like
\[
\frac{\mathrm{d}\sigma_c}{\mathrm{d}\Omega} \propto \left(\frac{1}{m c^2}\right)^2 \, ,
\]
i.e. Compton scattering is strongly suppressed for heavy charged particles and is relevant only in the case of \Pepm beams.

However, in the case of light scattering on electrons or positrons in an accelerator, the situation is quite different: the scattering particles are not at rest, and the ultra-relativistic \Pepm beam energy is much larger than the energy of optical laser photons. In contrast to the conventional Compton effect, the~low-energy photons are upshifted at the expense of the beam particle energy, cf. \Fref{fig:S3Compton}(b). Due to this inverted energy transfer, the process is known as the \emph{inverse Compton effect}.

\begin{figure}[!h]
	\begin{center}
		\includegraphics[width=10.cm]{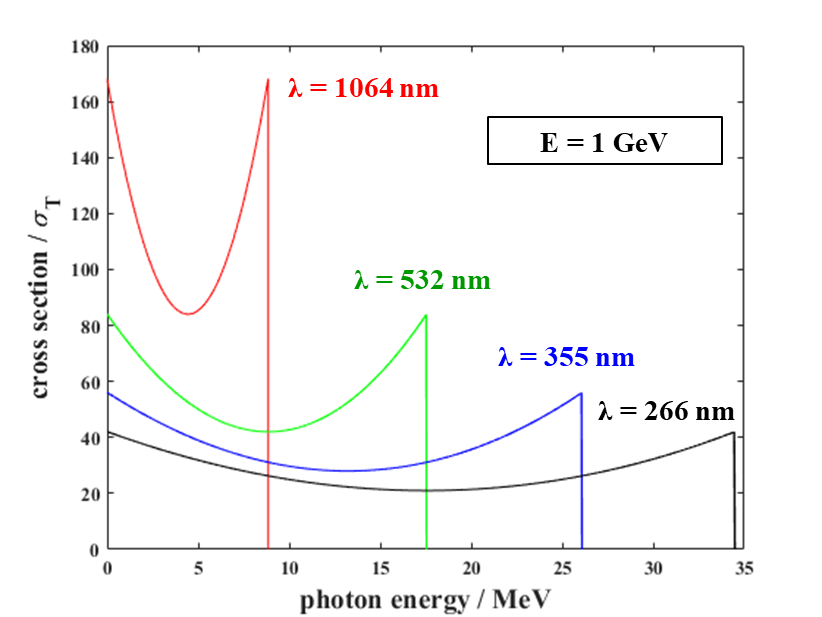}
		\caption{Calculated cross sections for inverse Compton scattering according to Eq.~(\ref{eq:S3invCompton}), using the first four harmonics of a Nd:YAG laser with a 1\UGeV electron beam.}
		\label{fig:S3invCompton}
	\end{center}
\end{figure}

The differential cross section for inverse Compton scattering is obtained in three steps. First, the~incident photon is Lorentz-transformed from the laboratory frame into the rest frame of the electron. In the~second step, the standard expressions for the Compton effect are applied, which assume a stationary electron. Finally, the result is transformed back into the laboratory frame. The resulting differential cross section, which determines the energy spectrum of the emitted gamma rays, is given by Refs.~\cite{Arutyumian63,Milburn63,Shintake92}.
\begin{equation}\label{eq:S3invCompton}
	\frac{\mathrm{d}\sigma_{ic}}{\mathrm{d}\varpi} = \frac{3}{8} \, \frac{\sigma_T}{\epsilon_1} \,
	\left[\frac{1}{1 - \varpi} + 1 - \varpi + \left\lbrace \frac{\varpi}{\epsilon_1 (1 - \varpi)} \right\rbrace^2
	- \frac{2 \varpi}{\epsilon_1 (1 - \varpi)}
	\right] 
\end{equation}
with
\begin{alignat*}{2}
	\sigma_T & = \frac{8 \pi}{3} r_e^2 & \hspace*{1cm} &\text{Thomson cross section,}\\
	\epsilon_1 & = \frac{\gamma \hbar \omega_0}{m_e c^2} & \hspace*{1cm}  &\text{normalized energy of laser photons,}\\
	\varpi & = \frac{\hbar \omega_{\gamma}}{E} & \hspace*{1cm}  &\text{normalized energy of emitted photons.}
\end{alignat*}
Figure~\ref{fig:S3invCompton} shows calculated cross sections for inverse Compton scattering according to Eq.~(\ref{eq:S3invCompton}). As can be seen, due to scattering with an ultra-relativistic electron beam, the laser photons are boosted in energy up to several MeV.

At such high photon energies, the signals from the scattered photons can be clearly discriminated against the background radiation that is always present in an accelerator environment. Therefore, inverse Compton scattering is a well-suited process for signal generation from light lepton beams and is used, for example, in laser wire scanners for high-resolution transverse beam profile diagnostics.

\subsubsection{External electromagnetic fields for beam manipulation}

External fields may be used to manipulate the beam and prepare it for subsequent measurements. Two examples of such interactions are given in the following.

While Compton signal generation is strongly suppressed for heavy charged particles, laser beams can nevertheless interact with them via different reaction channels. Practical applications can be found for \PHm beams from ion sources, which are widely used in proton accelerator applications, in particular due to the possibility of charge-exchange injection. Typically, thin carbon foils are employed as stripping targets for injection into high-intensity proton rings. However, these foils become activated and can lead to uncontrolled beam losses, which is one of the main factors limiting the achievable beam power in such machines. As an alternative, laser stripping of \PHm ion beams has been successfully demonstrated and is now used as a substitute method \cite{Danilov07}.
\begin{figure}[!h]
	\begin{center}
		\includegraphics[width=15.cm]{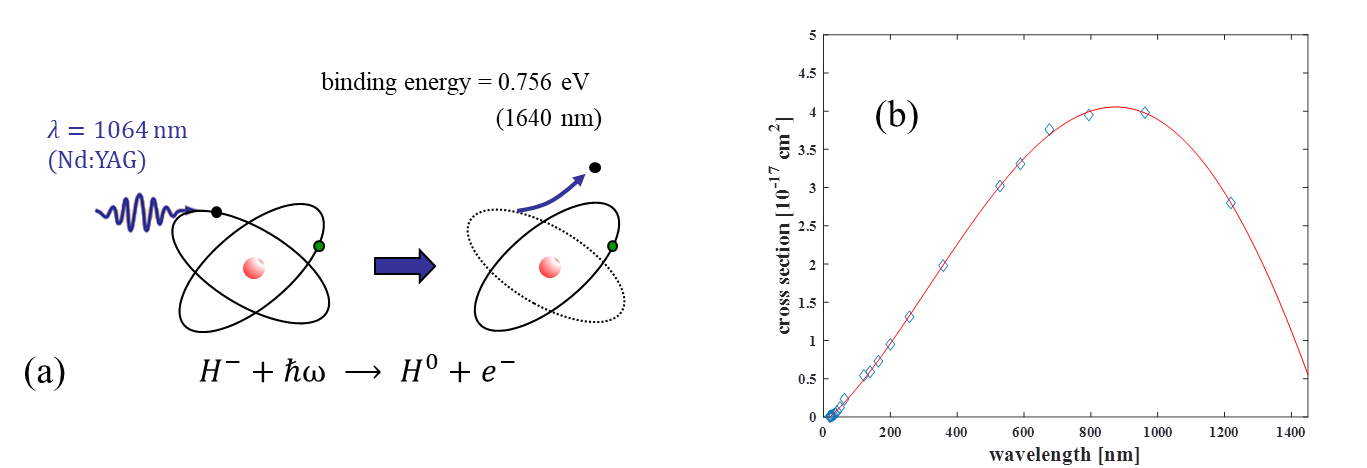}
		\caption{(a) Illustration of the photo-neutralization process of an \PHm ion using a Nd:YAG laser. (b) Calculated cross section for \PHm photo-neutralization as a function of photon wavelength $\lambda$. Data are taken from a table in \cite{Broad76}.}			\label{fig:S3Hstrip}
	\end{center}
\end{figure}

In beam diagnostics and instrumentation, photo-neutralization of \PHm ions is successfully used as the basis for a laser wire scanner, see, e.g., Ref.~\cite{Connolly12} and \Fref{fig:S3Hstrip}(a). The binding energy of the additional electron is 0.756\UeV{}, which allows neutralization by a photon with wavelength $\lambda$ < \Unit{1.64}{$\mu$m} (for example from a Nd:YAG laser). Since the detached electron is promoted into the continuum, the cross section as a function of photon wavelength exhibits a broad distribution with a maximum around $\lambda \approx$ 900 nm, cf. \Fref{fig:S3Hstrip}(b). Using this method, ion beam profiles are measured by scanning the laser across the \PHm beam and recording the charge of laser-stripped electrons as a function of laser position.

\begin{figure}[!h]
	\begin{center}
		\includegraphics[width=15.cm]{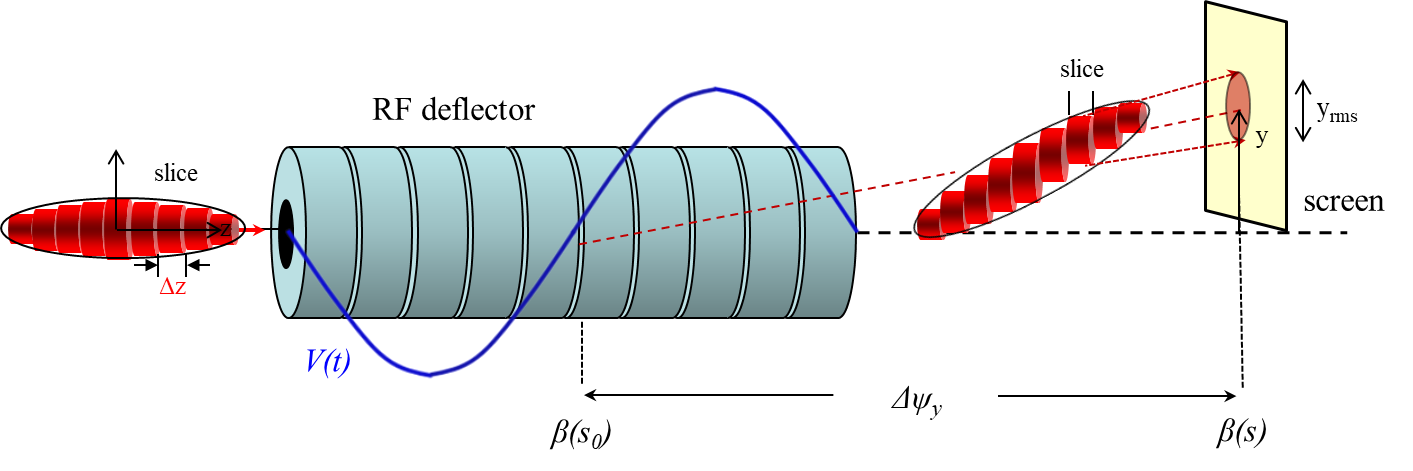}
		\caption{Schematic of a transverse deflecting structure (TDS). The bunch experiences a transverse kick that maps the longitudinal beam distribution onto a transverse plane, allowing it to be observed downstream of the TDS using a conventional beam profile monitor.}
		\label{fig:S3TDS}
	\end{center}
\end{figure}

The second example is the Transverse Deflecting Structure (TDS) shown in \Fref{fig:S3TDS}, which has become a widely used diagnostic component for investigations of the longitudinal phase space in high-brightness electron beam applications \cite{Emma00,Roehrs09,Behrens14,Ego15}. It is an iris-loaded RF waveguide structure designed to support hybrid deflecting modes (HEM$_{1,1}$), i.e. a linear combination of the TM$_{1,1}$ and TE$_{1,1}$ dipole modes. As a result, it provides a transverse force acting on a synchronously propagating relativistic particle beam. For diagnostic applications, it is operated as an RF deflector; its working principle can be understood as that of an intra-beam streak camera. Further information on the TDS principle can be found in Ref.~\cite{Levefre25}.

\subsection{Conclusion}

From the discussion in this lecture, it is evident that there is a fundamental difference in the way signals are generated by heavy charged particles and by \Pepm\ beams. The origin of this difference lies in the particle rest mass. For electromagnetic fields carried by the beam, the mass difference translates into a difference in the Lorentz factor, $\gamma = E / m_0 c^2$, which determines both the compression of the field lines and their transverse extent. In the case of scattering or particle-matter interactions, the particle rest mass likewise plays a crucial role in determining the kinematics.

As a consequence of these differences in beam signal generation, the underlying physical processes employed for beam instrumentation in \Pepm\ and hadron accelerators are fundamentally different. This may require completely different monitor concepts even for the measurement of the same beam parameter -- and even when the underlying concept is similar, the technical implementation can differ substantially.

However, not only the beam instrumentation is affected; the beam dynamics itself also differs significantly between particle species. On the one hand, owing to the large $\gamma$ factor, the electromagnetic fields of an \Pepm\ beam extend over a large transverse range and can readily interact with the surrounding vacuum chamber, potentially causing instabilities. On the other hand, synchrotron radiation is emitted in \Pepm\ accelerators, leading to radiation damping. Both effects are strongly suppressed in hadron machines. These differing conditions in light-lepton and heavy charged particle accelerators may impose additional constraints on the design and performance of the beam instrumentation.

As a result, different accelerator types impose specific requirements on beam diagnostics. A more detailed discussion of these requirements can be found, for example, in the lecture \cite{Kube08b}, presented at the~CERN Accelerator School in 2008 in Dourdan, France.

\end{document}